\documentclass[10pt,twocolumn,twoside]{IEEEtran}
\usepackage{amsmath,amssymb,amsthm}
\usepackage{graphicx}
\usepackage{booktabs}
\usepackage{array}
\usepackage{xcolor}
\usepackage{tikz}
\usepackage[hidelinks]{hyperref}
\usepackage{cite}

\newcommand{\one}{\mathbf 1}
\newcommand{\diag}{\operatorname{diag}}
\newcommand{\sign}{\operatorname{sign}}
\newcommand{\spec}{\operatorname{spec}}
\newcommand{\adj}{\operatorname{adj}}
\newcommand{\tr}{\operatorname{tr}}
\newcommand{\sym}{\operatorname{sym}}
\newcommand{\im}{\operatorname{im}}
\newcommand{\clip}{\operatorname{clip}}
\newcommand{\R}{\mathbb R}
\newcommand{\pp}{\mathfrak p}

\theoremstyle{plain}
\newtheorem{theorem}{Theorem}
\newtheorem{lemma}{Lemma}
\newtheorem{proposition}{Proposition}
\newtheorem{corollary}{Corollary}
\theoremstyle{definition}
\newtheorem{assumption}{Assumption}
\newtheorem{example}{Example}
\theoremstyle{remark}
\newtheorem{remark}{Remark}

\begin{document}
%
\title{Distributed Economic Dispatch in Lossy DC Microgrids: A Determinant Identity and Price Feedback Across Weakly Communicating Areas}
%
%
%

\author{Xu Chen, Kevin Terhorst-Kluge, Lorenz Dörschel and Heike Vallery%

\thanks{\textit{(Corresponding author: Xu Chen.)}}%
\thanks{The authors are with the Institute of Automatic Control,
RWTH Aachen University, 52074 Aachen, Germany
(e-mail: x.chen@irt.rwth-aachen.de).} 
}

\maketitle

\begin{abstract}
In a lossy DC microgrid with weak inter-area communication, power residuals can vanish before regional prices agree. Therefore, our distributed secondary voltage controller feeds price differences used for consensus directly into its integrators, preserving economic equilibria without additional states or messages. At equilibrium, the mean voltage is nominal and dispatch minimizes generation cost for demand plus realized line losses.
As the total inter-area communication weight vanishes, slow eigenvalue magnitudes scale linearly under direct price feedback and quadratically under power residual feedback alone. This comparison assumes fixed gains and link shares, stable fast dynamics, and a nonsingular economic power-flow Jacobian.
An exact identity relates the determinant of this Jacobian to stability at any communication strength. No fixed tuning can exponentially stabilize two equilibria with opposite determinant signs.
Yet swapping link weights can destabilize an equilibrium without changing this determinant or the regional Laplacian spectrum. To explain why, we derive a forest expansion of the leading-order characteristic polynomial for the slow modes under price feedback. The expansion separates products of link weights from ratios of economic power-flow determinants. At a fixed equilibrium, each ratio depends only on how the corresponding forest groups the areas.
After a generator outage on a three-area 380\,V feeder, the determinant ratios for the two communication links have opposite signs. Their weighted sum becomes negative when the link between the feeder's outer areas carries over 76.4\% of the inter-area weight, predicting instability in the weak communication limit.
\end{abstract}

\begin{IEEEkeywords}
Consensus, DC microgrids, distributed control, economic dispatch, power flow, singular perturbation.
\end{IEEEkeywords}

%

\section{Introduction}
\label{sec:intro}

\IEEEPARstart{W}{hen} demand rises in a DC microgrid, the goal is to share the load among converters at minimum cost while restoring the mean bus voltage to its rated value. Even at fixed demand, line losses and hence total generation can vary with the dispatch~\cite{binetti2014distributed}. Accounting for this dependence introduces marginal losses into the optimality conditions~\cite{xing2019consensus}. At a given operating point, one can instead ask whether the total injection required to cover demand and line losses is allocated at minimum cost. For this fixed total, incremental cost consensus~\cite{zhang2012convergence} seeks a common \emph{dispatch price}. At the optimum, this price equals the marginal cost of each generator operating strictly within its limits~\cite{cherukuri2015distributed}.

Given this price, each converter computes its scheduled power from its cost function and output limits. Since power depends on both voltage and current, proportional current sharing~\cite{tucci2018stable,cucuzzella2018robust} alone need not yield the desired allocation when bus voltages differ. Distributed controllers combine economic dispatch with average voltage regulation~\cite{moayedi2016unifying,zaery2024consensus,zhao2025distributed} or individual bus voltage constraints~\cite{peng2020voltage,shen2024novel}. Output limits also complicate price coordination because several prices can yield the same scheduled power~\cite{peng2022distributed}. A separate price variable allows a converter to participate in price consensus even at an output limit. In~\cite{jane2023passivity}, one grid-forming converter per microgrid uses its filter current to update the price.

Adjusting bus voltages helps converters track their scheduled power. To guide these adjustments, some secondary controllers integrate current-tracking errors~\cite{abdolmaleki2020economical} or differences in incremental costs computed from current measurements~\cite{abdolmaleki2022distributed}. For power dispatch, a natural feedback signal is the \emph{power residual}, defined as the measured power injection minus the power scheduled at the local price. Zero power residuals, however, do not ensure price agreement. Without inter-area communication, two electrically connected areas can meet their schedules at different prices. When a weak communication link is established, the price difference immediately enters the consensus updates, while a voltage integrator driven solely by power residuals initially receives no input. This raises the question of how feeding the same price difference directly into the voltage loop affects the rate of price convergence as the link weight decreases.

Voltage adjustments, in turn, alter the power injections that drive price updates. This coupling between electrical and price dynamics can affect stability~\cite{alvarado2001stability,stegink2016unifying}. The electrical response depends on the operating point. For example, the current drawn by a constant-power load is more sensitive to voltage changes at lower voltages~\cite{nahata2020passivity,michos2023robust}. Studies of DC power flow link high-voltage solutions to long-term voltage stability~\cite{jeeninga2022dc,jeeninga2022dc2}. In the present setting, power balance must also be consistent with generation scheduled at a common price and a prescribed mean bus voltage. As demand varies, a key question is whether the resulting economic power flow can identify pairs of equilibria that no single set of controller gains can stabilize exponentially.

Even at a fixed equilibrium, stability may depend on how communication weights are distributed. Previous work has considered the joint design of controllers and communication topologies~\cite{najafirad2025dissipativity,najafirad2026dissipativity}. To isolate the effect of weight allocation, consider three areas communicating along a path. Fix the controller gains and divide a small total weight between the two links. Exchanging the weights preserves their sum and the spectrum of the regional Laplacian. The electrical network need not share this symmetry. Can the exchange alone destabilize the equilibrium?

With direct price feedback, the two link weights act as gains in coupled integral control loops. A voltage change in one area can affect both price differences. Under weak inter-area communication, area aggregation~\cite{biyik2008area} and low-gain integral control~\cite{simpson2020analysis,kokotovic1999singular} suggest examining how steady-state prices respond to regional voltage changes. Classical integral controllability tests rely on the steady-state gain matrix of an open-loop stable linear plant~\cite{morari1985robust,grosdidier1985closed} and, under decentralized control, on its principal minors~\cite{campo1994achievable}. In a general communication graph, each inter-area link serves as a feedback channel, so each principal minor corresponds to a set of links. Since signed price differences sum to zero around any cycle, only acyclic sets of links (forests) can yield nonzero minors. Classical matrix-tree and matrix-forest identities~\cite{chaiken1982combinatorial,chebotarev2006matrix} associate each forest with a product of link weights. Here, the effect of each product on stability also depends on a principal minor of the gain matrix. The question is how to evaluate these minors directly from the economic power flow.

We make four contributions.

\emph{1) Distributed secondary control.} We propose a distributed controller for economic dispatch and mean voltage regulation without a mean voltage observer. Each converter updates its own price using its power residual and neighboring prices, even at an output limit. The voltage integrator supplements differences in weighted power residuals with direct price feedback. It reuses the prices exchanged for consensus, so no additional states or messages are needed. We establish conditions under which this feedback preserves the set of economic equilibria.

\emph{2) Limits on stabilizability.} A determinant identity links closed-loop stability to the economic power-flow Jacobian. If its determinant has opposite signs at two equilibria, no fixed controller gains can make both locally exponentially stable. We give a sufficient condition for a positive determinant using line losses and effective resistances.

\emph{3) Forest expansion and economic power flow.} Our main result, Theorem~\ref{thm:multi}, gives a forest expansion of the leading-order characteristic polynomial for the slow inter-area modes under direct price feedback. Each term pairs a product of link weights with a principal minor. We show that this minor equals the ratio of two economic power-flow determinants evaluated at the same equilibrium. The numerator corresponds to the partition obtained by merging the areas within each tree, and the denominator to the original partition. Therefore, forests that induce the same partition  have identical minors. On a three-area path, opposite signs of the two single-edge ratios explain why swapping link weights can destabilize the equilibrium while preserving the regional Laplacian spectrum.

\emph{4) Effect of direct price feedback.} For fixed link shares, we establish when adding direct price feedback to residual feedback improves the decay rate of the slow inter-area modes from $\Theta(\delta^2)$ to $\Theta(\delta)$ as the total weight $\delta$ tends to zero.

\paragraph*{Notation}
The operators $\circ$ and $\oslash$ denote componentwise multiplication and division, respectively. For a square matrix $X$, $X_{(i)}$ denotes the submatrix obtained by deleting its $i$th row and column, and $\sym(X)=(X+X^\top)/2$. The set $\spec^+(X)$ consists of the positive real eigenvalues of $X$, while $n_+(X)$ counts its eigenvalues in the open right half-plane, with algebraic multiplicity.
\section{Model and controller family}\label{sec:model}

\subsection{Electrical network model}
Consider a connected DC microgrid with $n$ converter buses and $m$ resistive-inductive lines. Let $B$ be its incidence matrix and $i_\ell$ the line current vector. The positive diagonal matrices $G$ and $T_\ell$ specify the line conductances and time constants, respectively. The conductance Laplacian is $Y=BGB^\top$.

Converter $i$ measures the bus voltage $v_i$ and filter current 
$i_{f,i}$ with its power injection $p_i=v_i i_{f,i}$. The local constant-power load $d_i$ draws current $d_i/v_i$. With $w$ in \eqref{eq:law} as the secondary voltage reference, the circuit and cascaded PI loops satisfy
\begin{equation}\label{eq:plant}
\begin{aligned}
C_v\dot v&=i_f-Bi_\ell-d\oslash v,\qquad T_\ell\dot i_\ell=GB^\top v-i_\ell,\\
L_f\dot i_f&=\clip(u)-v-r_fi_f,\\
u&=v+K_{pi}(i_r-i_f)+K_{ii}s_I,\\
i_r&=K_{pv}(w-v)+s_v,\\
\dot s_v&=K_{iv}(w-v),\qquad \dot s_I=i_r-i_f,
\end{aligned}
\end{equation}
where $C_v,L_f,K_{pv},K_{iv},K_{pi},K_{ii}$ are positive diagonal and $r_f$ is nonnegative diagonal. The voltage loop maps $w-v$ to the current reference $i_r$, and the current loop generates the bridge command $u$.

\subsection{Economic dispatch}
At a steady-state voltage profile $V>0$, the converter injections satisfy $p=d+V\circ YV$. With the corresponding line loss $V^\top YV$ held fixed, the economic dispatch problem is
\begin{equation}\label{eq:dispatch}
\min_{\underline p\leq q\leq\overline p} \ 
\sum_{i=1}^{n} C_i(q_i)
\quad \mathrm{s.t.}\quad
\one^{\top}q=\one^{\top}d+V^{\top}YV,
\end{equation}
where each generation cost $C_i$ is strictly convex.

In the distributed setting, each converter maintains a local price estimate $\lambda_i$. At price $\lambda_i$, converter $i$ sets its power reference according to the supply function
\begin{equation}\label{eq:supply}
R_i(\lambda_i)= \arg\min_{\underline p_i\leq q\leq\overline p_i} \bigl[C_i(q)-\lambda_i q\bigr].
\end{equation}
For $C_i(q)=h_iq+\tfrac12\alpha_iq^2$, $R_i$ clips $(\lambda_i-h_i)/\alpha_i$ to the interval.

A common price $\pi$ that satisfies the power balance yields the unique optimal dispatch $R(\pi\one)$. Matching these power references to the physical injections and restoring the mean voltage to its rated value $\nu$ yields the \emph{economic power flow}
\begin{equation}\label{eq:epf}
F(V,\pi;d):=
\begin{bmatrix}
d+V\circ YV-R(\pi\one)\\
\one^\top V/n-\nu
\end{bmatrix}=0.
\end{equation}

At any price $\pi$ where all supply functions are differentiable, we define $\sigma_i=R_i'(\pi)\geq0$ and $\Sigma=\diag(\sigma_i)$. Units at capacity limits have $\sigma_i=0$. We call units with $\sigma_i>0$ free.

\subsection{Distributed secondary control and economic equilibria}
Let $L$ be the Laplacian of an undirected communication graph with weights $\omega_{ij}=\omega_{ji}\geq0$. Each converter holds a price $\lambda_i$, a voltage reference $w_i$ and an integral state $\chi_i$, and computes its power residual $e_i=v_i i_{f,i}-R_i(\lambda_i)$. For positive diagonal matrices $D,W$, positive gains
$a,b,k_v,k_p,k_I$ and $\theta\in\R$, the controller is
\begin{equation}\label{eq:law}
\begin{aligned}
\dot\lambda&=-aL\lambda+bDe,\\
\dot w&=-\chi-k_v(v-\nu\one)-k_pLWe,\\
\dot\chi&=k_I\bigl[LWe-(a/b)\theta L\lambda\bigr].
\end{aligned}
\end{equation}
Converter $i$ transmits $\lambda_i$ and $W_{ii}e_i$ to its neighbors. With \emph{residual feedback} ($\theta=0$), only weighted residual differences drive the integrator. With \emph{price feedback} ($\theta\neq0$), the integrator also responds to weighted price differences.

Since $\one^\top L=0$, the integral sum $\one^\top\chi$ is conserved. Under the initialization $\one^\top\chi(0)=0$, summing the voltage reference equations gives $\one^\top\dot w=-k_v(\one^\top v-n\nu)$. Thus every equilibrium restores the rated mean voltage without requiring a mean voltage observer.

Let $\Gamma=WD^{-1}$ and let $r$ be the number of connected components of the communication graph. Since $L\Gamma$ is similar to $\Gamma^{1/2}L\Gamma^{1/2}\succeq0$, it has $n-r$ positive eigenvalues $\mu_1,\ldots,\mu_{n-r}$, counted with multiplicity. We define $N(\theta)=\#\{j:\mu_j<\theta\}$, and then $N(\theta)=0$ for $\theta\le\min_j\mu_j$.

\begin{assumption}\label{ass:A0}
At the equilibrium under consideration, $V>0$, all bridge commands lie strictly within their limits, and each $R_i$ is continuously differentiable near $\pi$.
\end{assumption}

\begin{proposition}[Economic equilibria]\label{prop:eq}
Suppose the communication graph is connected and $\theta\notin\spec^+(L\Gamma)$, which holds for all $\theta\leq0$. The equilibria of \eqref{eq:plant} and \eqref{eq:law} on the invariant subspace $\one^\top\chi=0$ with interior bridge commands are in bijection with the solutions $(V,\pi)$ of \eqref{eq:epf} for which $V+r_f(YV+d\oslash V)$ lies strictly within the bridge limits. At each such equilibrium, \[ e=0,\quad \lambda=\pi\one,\quad w=V,\quad\chi=-k_v(V-\nu\one),\]and $R(\pi\one)$ is the unique solution of\eqref{eq:dispatch} at $V$.
\end{proposition}

\begin{proof}
At equilibrium, let $y=L\lambda\in\one^\perp$. The price and integral equations in \eqref{eq:law} give $e=(a/b)D^{-1}y$, and $ L\Gamma y=\theta y$. If $y\neq0$, then $\Gamma y\notin\ker L$ since $\ker L=\operatorname{span}\{\one\}$. Consequently, $\theta = (\Gamma y)^{\top}L(\Gamma y)/(y^{\top}\Gamma y)>0$, contradicting $\theta\notin\spec^+(L\Gamma)$. Hence $e=0$ and $\lambda=\pi\one$.

The circuit equations yield $w=v=V$, $i_f=YV+d\oslash V$ and $u=V+r_fi_f$. The voltage reference equation gives $\chi=-k_v(V-\nu\one)$. Together, $e=0$ and $\one^\top\chi=0$ recover \eqref{eq:epf}. Conversely, these relations uniquely determine an equilibrium for each admissible solution of \eqref{eq:epf}. Optimality follows from \eqref{eq:supply} and the total power balance, with $\pi$ as the Lagrange multiplier of \eqref{eq:dispatch}.
\end{proof}

\subsection{Bordered power flow matrices}
The Jacobian of the net power injection $V\circ(YV)$ with respect to $V$ is
\begin{equation}\label{eq:H}
H:=\diag(YV)+\diag(V)Y=\diag(V)M,
\end{equation}
where $M:=Y+\diag(YV\oslash V)$ is symmetric. For $y=(V,\pi)$, the economic power flow \eqref{eq:epf} has the bordered Jacobian
\begin{equation}\label{eq:J}
J:=\frac{\partial F}{\partial y} =\begin{bmatrix} H & -\Sigma\one\\ \one^\top/n & 0
\end{bmatrix}.
\end{equation}

Partition the buses into $r$ areas and let $S\in\{0,1\}^{n\times r}$ denote the corresponding indicator matrix. Assigning a common price to each area gives the bordered matrix
\begin{equation}\label{eq:Br}
B_r=\begin{bmatrix}
H & -\Sigma S\\
S^\top & 0
\end{bmatrix}.
\end{equation}
For $r=1$, $S=\one$ and the last row of $B_1$ is $n$ times that of $J$, yielding $\det B_1=n\det J$.

If $B_r$ is nonsingular, let $P_r$ denote the lower-right $r\times r$ block of $B_r^{-1}$ and define $G_\pi=-P_r/k_v$. Its role in the regional price dynamics is established in Section~\ref{sec:weak}. In addition, let $U_r\in\R^{r\times(r-1)}$ have orthonormal columns spanning the subspace $Z=\{z\in\R^r:\one^\top z=0\}$.

\section{A determinant identity}\label{sec:index}
In this section, the areas in \eqref{eq:Br} coincide with the $r$ connected components of the communication graph. These areas remain electrically coupled despite the absence of inter-area communication. Since $S^\top L=0$, the controller \eqref{eq:law} preserves the sum of the integral states in each area, i.e., $S^\top\dot\chi=0$. Let $A$ denote the full-order closed-loop Jacobian of \eqref{eq:plant} and \eqref{eq:law} restricted to the $(7n+m-r)$-dimensional invariant subspace $S^\top\Delta\chi=0$. For a connected graph, this reduces to $\one^\top\Delta\chi=0$. The following lemma identifies the contribution of the circuit dynamics in \eqref{eq:plant} to $\det(-A)$.

\begin{lemma}\label{lem:circuit}
Under Assumption~\ref{ass:A0}, let $A_{pp}$ be the Jacobian of \eqref{eq:plant} with respect to $x_p=(v,i_\ell,i_f,s_v,s_I)$ at fixed $w$. Then
\begin{equation}\label{eq:circuit_det}
\det(-A_{pp})=d_f:=\det(T_\ell^{-1})\prod_{i=1}^{n}
\frac{K_{iv,i}K_{ii,i}}{C_{v,i}L_{f,i}}>0,
\end{equation}
independent of the operating point, load, $K_{pv}$, $K_{pi}$ and $r_f$. For fixed demand, the static response to a reference
perturbation $\Delta w$ satisfies $\Delta v=\Delta w$, and $\Delta(v\circ i_f)=H\Delta w$.
\end{lemma}

\begin{proof}
Let $\Delta_d=\diag(d\oslash V^2)$. In the order $(v,i_\ell,i_f,s_v,s_I)$ the block rows of $-A_{pp}$ are
\[
\begin{aligned}
&C_v^{-1}[-\Delta_d,\,B,\,-I,\,0,\,0],\quad T_\ell^{-1}[-GB^\top,\,I,\,0,\,0,\,0],\\
&L_f^{-1}[K_{pi}K_{pv},\,0,\,K_{pi}+r_f,\,-K_{pi},\,-K_{ii}],\\
&K_{iv}[I,\,0,\,0,\,0,\,0],\quad [K_{pv},\,0,\,I,\,-I,\,0].
\end{aligned}
\]
Permuting the block rows of $-A_{pp}$ to the order $(4,2,1,5,3)$ yields a block lower triangular matrix with diagonal blocks $K_{iv}$, $T_\ell^{-1}$, $-C_v^{-1}$, $-I$ and $-L_f^{-1}K_{ii}$. The permutation contributes a factor $(-1)^{2mn+3n^2}=(-1)^n$, which cancels the factor $(-1)^{3n}$ from the three negative diagonal blocks, giving \eqref{eq:circuit_det}. At equilibrium, the voltage integrator enforces $v=w$, and the circuit equations give $v\circ i_f=d+v\circ(Yv)$. Differentiating these relations and using \eqref{eq:H} yields $\Delta(v\circ i_f)=H\Delta w$.
\end{proof}

The determinant identity below remains valid even when constant-power loads destabilize the circuit at fixed $w$.

\begin{theorem}[Determinant identity]\label{thm:index}
Suppose Assumption~\ref{ass:A0} holds. Let $n_1,\ldots,n_r$ denote the sizes of the connected components of the communication graph and define $\tilde L=U_0^\top LU_0\succ0$, where the columns of $U_0$ form an orthonormal basis of $\ker S^\top$. For any positive diagonal matrices $D,W$, positive gains $a,b,k_v,k_p,k_I$ and $\theta\in\R$,
\begin{multline}\label{eq:index}
\det(-A)=d_f(k_vb)^r(ak_I)^{n-r}
\det D\,\det\tilde L\\
\times\prod_{j=1}^{n-r}(\mu_j-\theta)
\frac{\det B_r}{\prod_{j=1}^{r}n_j}.
\end{multline}
For a connected communication graph, using $\det B_1=n\det J$ gives
\begin{equation}\label{eq:index1}
\begin{aligned}
\det(-A)&=\kappa\det J
\prod_{j=1}^{n-1}\left(1-\frac{\theta}{\mu_j}\right),\\
\kappa&=d_fk_vb(ak_I)^{n-1}
\det D\,\det\tilde L\prod_{j=1}^{n-1}\mu_j>0.
\end{aligned}
\end{equation}
\end{theorem}

The identity holds for arbitrary communication strength. The proof is given in Appendix~\ref{app:index}. For a connected communication graph, \eqref{eq:index1} explicitly relates the determinant of the Jacobian to the economic power flow Jacobian and the communication spectrum. This leads to the following necessary conditions for stability.

\begin{corollary}\label{cor:parity}
Suppose the communication graph is connected. For (a)--(c), assume $\det J\neq0$ and $\theta\notin\spec^+(L\Gamma)$.
\begin{enumerate}
\item[(a)] The number of unstable eigenvalues of $A$ satisfies $(-1)^{n_+(A)}=(-1)^{N(\theta)}\sign(\det J)$. Local exponential stability requires $\sign(\det J)=(-1)^{N(\theta)}$. Otherwise, $A$ has an odd number of positive real eigenvalues.

\item[(b)] If $\theta<\min_j\mu_j$, in particular if $\theta\leq0$, every equilibrium with $\det J<0$ is unstable, regardless of the remaining controller gains.

\item[(c)] No fixed choice of $(D,W,\theta,L)$ can exponentially stabilize two equilibria with opposite signs of $\det J$.

\item[(d)] $A$ is singular if and only if $\det J=0$ or $\theta\in\spec^+(L\Gamma)$.
\end{enumerate}
\end{corollary}

\begin{proof}
Part (d) follows directly from \eqref{eq:index1}. Each pair of nonreal conjugate eigenvalues contributes a positive factor to $\det(-A)$. Hence, for nonsingular $A$, $\sign\det(-A)=(-1)^{n_+(A)}$. Since $1-\theta/\mu_j<0$ if and only if $\mu_j<\theta$, the product in \eqref{eq:index1} has sign $(-1)^{N(\theta)}$. Together with $\kappa>0$, this proves (a). Part (b) follows from $N(\theta)=0$ for $\theta<\min_j\mu_j$. Part (c) follows because $N(\theta)$ is fixed by $(D,W,\theta,L)$.
\end{proof}

\begin{remark}[A controller-independent singularity condition]
\label{rem:beyond}
The singularity condition in Corollary~\ref{cor:parity}(d) extends beyond the controller family \eqref{eq:law}. Consider any $C^1$ closed-loop system $\dot x=f(x,d)$ with a $C^1$ output $y=h(x)=(V,\pi)$. Suppose that the loads vary independently over an open subset of $\R^n$ and that every equilibrium satisfies the economic power flow, i.e., $f(x,d)=0\Longrightarrow F(h(x);d)=0$. Assume that each $R_i$ is $C^1$ near the equilibrium price. At any such equilibrium $x^\star$, $\det J=0\Longrightarrow \det\bigl(\partial_x f(x^\star,d)\bigr)=0$.

\emph{Proof.} Suppose $\partial_x f(x^\star,d)$ is nonsingular. By the implicit function theorem, there exists a local $C^1$ equilibrium branch $x(d)$. Differentiating $F(y(d);d)=0$, with $y(d)=h(x(d))$, gives $J\frac{\partial y}{\partial d} =-\frac{\partial F}{\partial d}=-\begin{bmatrix}I_n\\0\end{bmatrix}$. Hence $\im J$ contains the $n$-dimensional subspace $\R^n\times\{0\}$. Since the first column of $J$ has last entry $1/n$, it lies outside this subspace. Consequently, $\operatorname{rank}(J)=n+1$, proving the claim by contraposition.

Therefore, a singular economic power flow Jacobian precludes local exponential stability for any controller satisfying the above assumptions. This result is a nonlinear counterpart of the steady-state gain condition in~\cite{davison1976multivariable,campo1994achievable}.
\end{remark}

Section~\ref{sec:cert} establishes sufficient conditions for $\det J>0$. Sections~\ref{sec:weak} and~\ref{sec:order} investigate stability and decay rates under weak inter-area communication.

\section{A loss-resistance certificate}\label{sec:cert}
This section establishes conditions on the voltage profile that ensure $\det J>0$ for every saturation pattern with at least one free unit. If all supply slopes vanish, the last column of $J$ is zero.

\subsection{Slack-bus decomposition}
To isolate the contribution of each bus $i$ to $\det J$, define the \emph{slack index}
\begin{equation}\label{eq:ci}
c_i:=\det\begin{bmatrix}
H&-e_i\\
\one^\top&0
\end{bmatrix}
=\one^\top\adj(H)e_i.
\end{equation}
Thus, $c_i/n$ equals $\det J$ when bus $i$ hosts the only free unit with unit supply slope. Let $\hat L$ be the grid Laplacian with modified line conductances $\hat g_{kl}=g_{kl}/(V_kV_l)$, and define the \emph{loss potential} at bus $k$ as $\hat\rho_k:=\sum_l \frac{g_{kl}(V_k-V_l)^2}{V_k^3V_l}\geq0$.

\begin{lemma}[Slack decomposition]\label{lem:slack}
Let $V>0$ and $y_i=(g_{ik})_{k\neq i}\geq0$.
Then the following statements hold.
\begin{enumerate}
\item[(a)] $n\det J=\sum_i\sigma_ic_i$.
\item[(b)] $M$ in \eqref{eq:H} admits $M=\diag(V)\bigl(\hat L-\diag(\hat\rho)\bigr)\diag(V)$.
\item[(c)] $c_i=\frac{\prod_kV_k}{V_i}\bigl[\det M_{(i)}+\one^\top\adj(M_{(i)})\,y_i\bigr]$, and $c_i>0$ if $M_{(i)}\succ0$.
\item[(d)] At a flat profile $V=\nu\one$, $c_i=n\nu^{n-1}\tau(Y)$ for every $i$ and $\det J=\nu^{n-1}\tau(Y)\one^\top\Sigma\one$, where $\tau(Y)$ is the weighted number of spanning trees of the grid.
\end{enumerate}
\end{lemma}

At a flat voltage profile shown in (d), the loss potential vanishes, and one free unit suffices to ensure $\det J>0$. More generally, part (a) implies that $\det J>0$ for every nonzero $\Sigma\succeq0$ supported on a set of buses $\mathcal G$ if and only if $c_i>0$ for all $i\in\mathcal G$. Part (c) connects the slack index to long-term voltage stability. With bus $i$ as the sole voltage source, the reduced injection Jacobian $\diag(V_{(i)})M_{(i)}$ has one block per connected component after removing bus $i$. Each component is long-term voltage stable if and only if its block is a nonsingular M-matrix \cite[Assumption~2.7 and Prop.~3.3]{jeeninga2022dc}. Since $M_{(i)}$ is symmetric with nonpositive off-diagonal entries and $\diag(V_{(i)})$ is positive diagonal, all blocks satisfy this condition when $M_{(i)}\succ0$. We next derive a sufficient condition for $M_{(i)}\succ0$ in terms of line losses and effective resistances.

\subsection{Positivity of the power flow determinant}
Given voltage profile $V>0$, let $P_{kl}=g_{kl}(V_k-V_l)^2$ denote the power loss on line $kl$ and $R_{ki}$ the effective resistance between buses $k$ and $i$, with $R_{ii}=0$. Let $v_{\min}$ and $v_{\max}$ be the minimum and maximum bus voltages.

\begin{theorem}[Loss-resistance certificate]
\label{thm:cert}
For any voltage profile $V>0$, the following statements hold.
\begin{enumerate}
\item[(a)] For each bus $i$, define $\vartheta_i:=\rho\bigl(\hat L_{(i)}^{-1} \diag(\hat\rho_{(i)})\bigr)$. Then $M_{(i)}\succ0$ if and only if $\vartheta_i<1$. Moreover,
\begin{equation}\label{eq:Lambda}
\vartheta_i\leq\Lambda_i:=
\frac{v_{\max}^2}{v_{\min}^4}
\sum_{\text{lines }kl}P_{kl}(R_{ki}+R_{li}).
\end{equation}

\item[(b)]
For any nonzero $\Sigma=\diag(\sigma_i)\succeq0$, if $\vartheta_i<1$ for every $i$ with $\sigma_i>0$, then $\det J>0$. In particular, it suffices to verify $\Lambda_i<1$ at every free unit.
\end{enumerate}
\end{theorem}

The bound in \eqref{eq:Lambda} weights each line loss by the sum of the effective resistances from its endpoints to bus $i$. Therefore, it provides a sufficient condition for $\det J>0$ using
electrical network parameters and the voltage profile alone.

A negative determinant requires $\Lambda_i\geq\vartheta_i\geq1$ for at least one free unit $i$. However, $\Lambda_i\geq1$ alone does not determine the sign of $\det J$. Sections~\ref{sec:weak} and~\ref{sec:order} determine the stability and decay rates of the slow modes under weak communication.

\section{Weakly communicating areas}\label{sec:weak}

\subsection{Communication network and transversal stability}
Assumption~\ref{ass:A0} holds throughout this section and Section~\ref{sec:order}. Consider a partition of the buses into $r\geq2$ communication areas with indicator matrix $S$. The communication Laplacian is decomposed as $L_\delta=L_0+\delta L_1$, where $L_0$ describes intra-area communication with $\ker L_0=\im S$. The edge weights of $L_1$, termed \emph{shares}, sum to one, so that $\delta$ represents the total inter-area weight. The regional communication graph with Laplacian $K=S^\top L_1S$ is assumed to be connected. 

We study the weak communication limit $\delta\to0^+$ with the electrical network fixed. At $\delta=0$, the areas remain electrically coupled, while $S^\top L_0=0$ implies $S^\top\dot\chi=0$. Consequently, each area conserves its own integral total.

\begin{assumption}[transversal stability]
\label{ass:H3}
At $\delta=0$, the full-order closed-loop Jacobian restricted to the invariant subspace $S^\top\Delta\chi=0$, denoted by $D_f$, is Hurwitz.
\end{assumption}

Let $c_\theta=ak_I\theta/b$ and denote the smallest positive eigenvalue of $L_0\Gamma$ by $\mu_{\min}^0$. Let $N_0(\theta)$ count the eigenvalues of $L_0\Gamma$ in $(0,\theta)$, including multiplicities. Under Assumption~\ref{ass:H3}, $\det(-D_f)>0$. Applying Theorem~\ref{thm:index} at $\delta=0$ yields $\det B_r\neq0$, $\theta\notin\spec^+(L_0\Gamma)$ and
\begin{equation}\label{eq:Brsign}
\sign(\det B_r)=(-1)^{N_0(\theta)}.
\end{equation}
In particular, $\det B_r>0$ whenever $\theta<\mu_{\min}^0$. Moreover, each area must contain at least one free unit, since otherwise $\Sigma S$ would have a zero column, making $B_r$ singular.

\subsection{Reduction to the regional integral totals}
Define the perturbations in the regional integral totals as $z:=S^\top\Delta\chi$, $z_j=\sum_{i:S_{ij}=1}\Delta\chi_i$. Since $\one^\top\Delta\chi=0$, we have $z\in Z$. Using $S^\top L_0=0$, the linearized integral dynamics in \eqref{eq:law} yield $\dot z=\delta k_I S^\top L_1 \left(W\Delta e-\frac{a}{b}\theta\Delta\lambda\right)$. Thus, each regional integral total is conserved at $\delta=0$, while weak inter-area communication introduces a slow time scale.

\begin{lemma}[slow dynamics]\label{lem:slow}
Let Assumption~\ref{ass:H3} hold and let $A_\delta$ be the full-order Jacobian restricted to the invariant subspace $\one^\top\Delta\chi=0$. Then the following statements hold.
\begin{enumerate}
\item[(a)] $A_0$ has a semisimple zero eigenvalue of multiplicity $r-1$ with its remaining eigenvalues from $D_f$. There exists a unique linear map $R_0:Z\to\ker A_0$ such that $\Delta x=R_0z$
satisfies $S^\top\Delta\chi=z$, $\Delta e=0$, and $\Delta\lambda=SG_\pi z$.

\item[(b)]
There exist $\delta_0,\beta>0$, independent of the link shares, such that for $|\delta|<\delta_0$, the dynamics on the slow invariant subspace satisfy $\dot z=Z(\delta)z$, where $Z(\delta):Z\to Z$ depends analytically on $\delta$ and the shares. The spectrum of $A_\delta$ splits as $\spec A_\delta=\spec Z(\delta)\cup\Lambda_f(\delta)$, where $\spec Z(\delta)$ has the $r-1$ eigenvalues that converge to zero as $\delta\to0$, and $\Lambda_f(\delta)$ denotes the remaining fast eigenvalues. Moreover, $\Lambda_f(0)=\spec D_f$ and $\Re s<-\beta$ for all $s\in\Lambda_f(\delta)$.

\item[(c)] $Z(\delta)=-\delta c_\theta(KG_\pi)|_Z+O(\delta^2)$.

\item[(d)]
Under residual feedback ($\theta=0$), the first-order
term vanishes and $Z(\delta)=\delta^2\bar c(KG_0^{-1}KG_\pi)|_Z
+O(\delta^3)$, where $\bar c=ak_I/b$ and $G_0=S^\top DW^{-1}S$.
\end{enumerate}
\end{lemma}

At $\delta=0$, the regional integral totals are conserved. Once the fast transients decay, each area clears its own market with zero power residuals, while remaining electrically connected. A change $z_j$ in the integral total of area $j$ shifts the sum of its bus voltages by $-z_j/k_v$. The regional price adjusts at the new voltages, and the price changes satisfy $\Delta\pi=G_\pi z$.

For $\theta<0$, the first-order dynamics in Lemma~\ref{lem:slow}(c) imply that $z_j$ increases whenever the price of area $j$ exceeds the weighted average of its neighbors' prices. The resulting decrease in average voltage tends to increase imports and lower the regional price, which can help reduce the price difference. Theorem~\ref{thm:multi} and Corollary~\ref{cor:two} give stability conditions in terms of the signs of merged-market determinants.

For $\theta=0$, price differences affect $z$ only through the power residuals. These residuals vanish on $\ker A_0$ and are $O(\delta)$ on the slow invariant subspace for bounded $z$. Therefore, the factor $\delta$  gives $\dot z=O(\delta^2)$.

\subsection{Forest expansion and stability conditions}
Lemma~\ref{lem:slow} relates the slow eigenvalues to the roots of the characteristic polynomial $\chi_w(\mu):=\det\bigl(\mu I-(KG_\pi)|_Z\bigr)$. We express its coefficients in terms of economic power flow Jacobians of different partitions in this section.

For a partition $\pp$ of the $r$ areas, let $S_\pp$ denote the corresponding indicator matrix and define $B_\pp=\left[\begin{smallmatrix}H&-\Sigma S_\pp\\ S_\pp^\top&0\end{smallmatrix}\right]$. The finest and coarsest partitions yield $B_r$ and $B_1$, respectively.  Write $K=\sum_{e\in E}w_eb_eb_e^\top$, where $w_e>0$ and $b_e$ are the share and incidence vector of regional edge $e$, and $E$ is the regional edge set. Each forest $F\subseteq E$ induces a partition $\pp(F)$ through its connected components, including isolated areas. Define $w^F:=\prod_{e\in F}w_e$, and $\tau(w):=\sum_T w^T$, where the sum runs over all spanning trees. For a single edge $e$, write $B^{(e)}:=B_{\pp(\{e\})}$.

\begin{theorem}[Forest expansion]\label{thm:multi}
Let $\det B_r\ne0$.
\begin{enumerate}
\item[(a)] \emph{Forest expansion.}
For every forest $F$ with incidence matrix $N_F$, $\det(N_F^\top P_rN_F)=\frac{\det B_{\pp(F)}}{\det B_r}$. Consequently,
\begin{equation}\label{eq:forest}
\det B_r\,\chi_w(\mu)=\sum_{F\in\mathcal F(E)}\frac{w^F}{k_v^{|F|}}\det B_{\pp(F)}\,\mu^{r-1-|F|},
\end{equation}
where $\mathcal F(E)$ includes all forests of the regional graph, including $F=\emptyset$. In particular, $(KG_\pi)|_Z$ is nonsingular if and only if $\det J\ne0$.

\item[(b)] \emph{Stability for fixed shares.} Suppose $\theta<0$, Assumption~\ref{ass:H3} holds, and $\det J\ne0$. For all sufficiently small $\delta>0$, the equilibrium is locally exponentially stable if $\chi_w$ is Hurwitz and unstable if $\chi_w$ has a root with positive real part. A negative coefficient in \eqref{eq:forest} implies such a root. Therefore, stability  requires $\det J>0$, and $\sum_{e\in E}w_e\det B^{(e)}\ge0$.

\item[(c)] \emph{Stability for all shares.} Suppose $\theta<0$ and Assumption~\ref{ass:H3} holds. Fix a connected regional graph with edge set $E_R$. If every choice of positive shares on $E_R$ yields stability for all sufficiently small $\delta>0$, then $\det B_{\pp(F)}\ge0$ for every forest $F\subseteq E_R$. A sufficient condition for $\chi_w$ to be Hurwitz for every choice of shares is $U_r^\top\sym(-G_\pi)U_r\succ0$, which also implies $\det B_\pp>0$ for every partition $\pp$.
\end{enumerate}
\end{theorem}

\begin{figure}[t]
\centering
\begin{tikzpicture}[x=1cm,y=1cm,
  area/.style={circle,draw=black,fill=white,inner sep=0pt,minimum size=4.2mm,font=\scriptsize},
  merge/.style={line width=6.5mm,line cap=round,line join=round,draw=gray!28}]
\newcommand{\tri}[4]{
  \begin{scope}[shift={(#1,#2)}]
  \coordinate (p1) at (0,0.55); \coordinate (p2) at (-0.5,-0.3); \coordinate (p3) at (0.5,-0.3);
  #3
  #4
  \node[area] at (p1) {1}; \node[area] at (p2) {2}; \node[area] at (p3) {3};
  \end{scope}}
\tri{3.05}{0}{}{}
\node[anchor=west,font=\footnotesize] at (5.95,0.1) {$\mu^2$:\ \ $\det B_3$};
\tri{1.2}{-1.6}{\draw[merge] (p1)--(p2);}{\draw[thick] (p1)--(p2);}
\tri{3.05}{-1.6}{\draw[merge] (p1)--(p3);}{\draw[thick] (p1)--(p3);}
\tri{4.9}{-1.6}{\draw[merge] (p2)--(p3);}{\draw[thick] (p2)--(p3);}
\node[anchor=west,font=\footnotesize] at (5.95,-1.5) {$\mu^1$:\ \ $\dfrac{w_e}{k_v}\det B^{(e)}$};
\tri{1.2}{-3.2}{\draw[merge] (p2)--(p1)--(p3);}{\draw[thick] (p2)--(p1)--(p3);}
\tri{3.05}{-3.2}{\draw[merge] (p1)--(p2)--(p3);}{\draw[thick] (p1)--(p2)--(p3);}
\tri{4.9}{-3.2}{\draw[merge] (p1)--(p3)--(p2);}{\draw[thick] (p1)--(p3)--(p2);}
\node[anchor=west,font=\footnotesize] at (5.95,-3.1) {$\mu^0$:\ \ $\dfrac{w^F}{k_v^2}\,n\det J$};
\end{tikzpicture}
\caption{Forest expansion for three areas. Each forest
merges the areas connected by its edges (shaded).
The empty forest, single-edge forests and spanning trees
determine the quadratic, linear and constant coefficients
of $\det B_3\,\chi_w(\mu)$, respectively.}\label{fig:forest}
\end{figure}
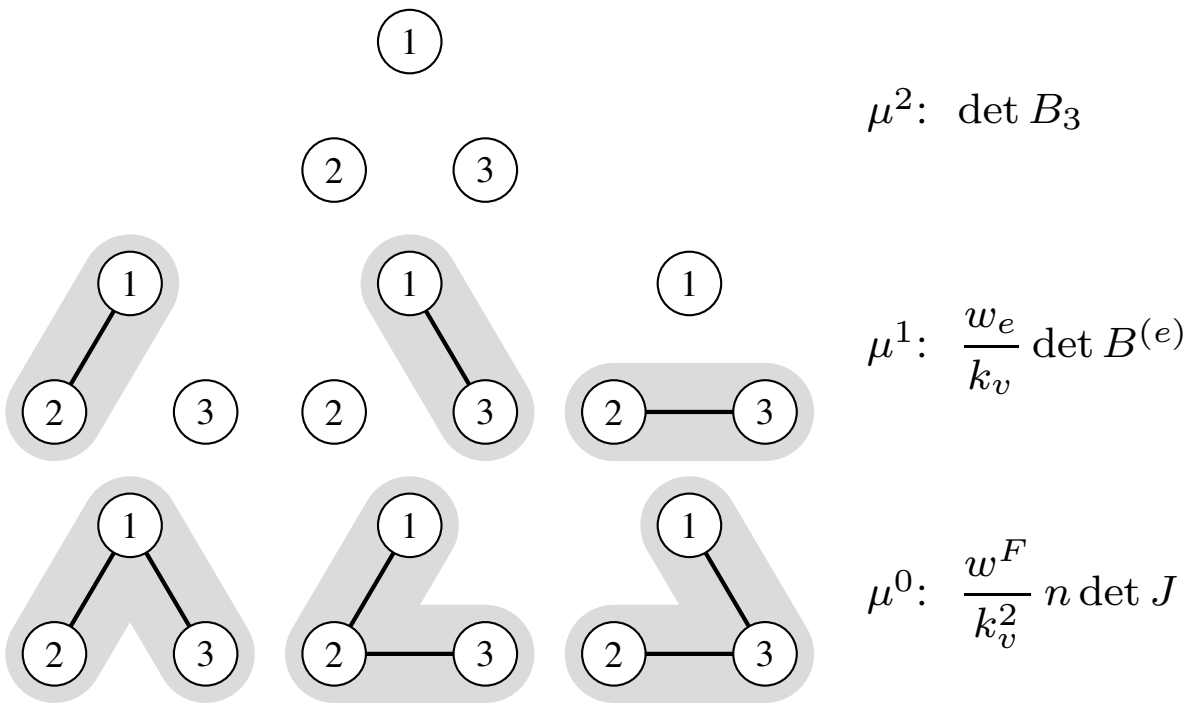

As illustrated in Fig.~\ref{fig:forest}, the empty forest contributes the leading coefficient $\det B_r$, while the spanning trees contribute the constant coefficient $k_v^{1-r}\tau(w)n\det J$. For fixed areas and gains, Assumption~\ref{ass:H3} need only be verified once at each operating point, regardless of the inter-area graph or its shares. Part~(a) holds independently of this assumption.

For a regional tree, the columns of its incidence matrix $N$ form a basis of $Z$. In this basis, $-k_v(KG_\pi)|_Z$ is represented by $\diag(w)N^\top P_rN$. Thus $\chi_w$ is Hurwitz for all positive shares if and only if $N^\top P_rN$ is positive $D$-stable~\cite{johnson1974second}. Part~(a) identifies its principal minors. For graphs with cycles, edge sets containing a cycle contribute zero to the expansion.

For two areas, \eqref{eq:forest} reduces to $\chi_w(\mu)=\mu+\frac{n\det J}{k_v\det B_2}$, which yields a stability criterion for either sign of $\theta$ and for residual feedback.

\begin{corollary}[two areas]\label{cor:two}
Let $r=2$, with areas $A$ and $B$. Suppose that Assumption~\ref{ass:H3} holds at the chosen $\theta$ and $\det J\ne0$. Define $\phi:=-n\det J/(k_v\det B_2)$, and $g_0:=(\sum_{i\in A}D_i/W_i)^{-1}+(\sum_{i\in B}D_i/W_i)^{-1}$. There exist $\delta_\ast,\beta>0$ such that, for $0<\delta\le\delta_\ast$, $A_\delta$ has exactly one eigenvalue $s_\delta$ in $\{\Re s\ge-\beta\}$. It is real, simple, and satisfies $s_\delta= \begin{cases} -\delta c_\theta\phi+O(\delta^2), & \theta\ne0,\\ \delta^2\bar c g_0\phi+O(\delta^3), & \theta=0. \end{cases}$ Local exponential stability of the equilibrium is equivalent to $\det J>0$ for $\theta\leq0$ and to $\det J<0$ for $0<\theta<\mu_{\min}^0$.
\end{corollary}

\begin{proof}
Let $b_{AB}=(1,-1)^\top$. Since the shares sum to one, $K=b_{AB}b_{AB}^\top$. Moreover, $Z=\operatorname{span}\{b_{AB}\}$, so the reduced dynamics are scalar. By \eqref{eq:forest}, $\chi_w(\mu)=\mu-\phi$, which gives $KG_\pi b_{AB}=\phi b_{AB}$. Using $g_0=b_{AB}^\top G_0^{-1}b_{AB}$, we obtain $KG_0^{-1}KG_\pi b_{AB}=\phi KG_0^{-1}b_{AB}=g_0\phi b_{AB}$. The eigenvalue count and expansions follow from Lemma~\ref{lem:slow}(b)--(d). Since $\phi\ne0$, the leading term determines the sign of $s_\delta$ for sufficiently small $\delta>0$. For $\theta<\mu^0_{\min}$, \eqref{eq:Brsign} gives $\det B_2>0$, hence $\sign\phi=-\sign\det J$. As $g_0,\bar c>0$ and $c_\theta=\theta\bar c$, $s_\delta$ has the sign of $\phi$ for $\theta\le0$ and the opposite sign for $\theta>0$. 
\end{proof}

Assumption~\ref{ass:H3} has to be verified for each load, saturation pattern and partition. By \eqref{eq:Brsign}, $\det B_2<0$ rules out Assumption~\ref{ass:H3} for every $\theta\le0$, even when $\det J>0$. 

For $r=3$, the coefficient of $\mu$ in \eqref{eq:forest} is $C_w/k_v$, where $C_w:=\sum_{e\in E}w_e\det B^{(e)}$. As in Appendix~\ref{app:slow}, write $Z(\delta)=\delta Z_1+\delta^2Z_2+O(\delta^3)$.

\begin{corollary}[Three areas]\label{cor:three}
Let $r=3$ and $\theta<0$. Suppose that Assumption~\ref{ass:H3} holds and $\det J\ne0$. The two slow eigenvalues satisfy $s_\pm(\delta)=-\delta c_\theta\mu_\pm+o(\delta)$, where $\mu_\pm$ are the roots of $k_v^2\det B_3\,\mu^2+k_vC_w\,\mu+n\tau(w)\det J=0$. For distinct roots, the remainder is $O(\delta^2)$. For all sufficiently small $\delta>0$, the following statements hold.
\begin{enumerate}
\item[(a)] If $\det J>0$ and $C_w>0$, the equilibrium is locally exponentially stable.
\item[(b)] If $\det J<0$ or $C_w<0$, the equilibrium is unstable.
\item[(c)] If $\det J>0$ and $C_w=0$, then $s_\pm=\pm\mathrm{i}\delta\omega+O(\delta^2)$, and $\Re s_\pm=\tfrac12\delta^2\tr Z_2+O(\delta^3)$, where $\omega=(|c_\theta|/k_v) \sqrt{n\tau(w)\det J/\det B_3}$. The equilibrium is locally exponentially stable if $\tr Z_2<0$ and unstable if $\tr Z_2>0$. If $\tr Z_2=0$, the second-order test is inconclusive.
\end{enumerate}
Suppose $\det J>0$ and let $w(t)$ be a $C^1$ path of shares. If $t\mapsto C_{w(t)}$ has a simple zero at $t^\star$, the slow eigenvalue pair crosses the imaginary axis at $t_c(\delta)=t^\star+O(\delta)$ with a nonzero rate
of change for all sufficiently small $\delta>0$.
\end{corollary}

Even when Assumption~\ref{ass:H3} holds and $\det J>0$, stability for small $\delta>0$ requires $C_w\ge0$. If $\det B^{(e)}<0$ for some edge $e$, then $C_w\to\det B^{(e)}$ as $w_e\to1$. Thus concentrating communication weight on this edge destabilizes the equilibrium. Section~\ref{sec:radial} illustrates this effect.

\begin{example}[Stability reversal in three areas]
\label{ex:three}
Both examples use the feeder data from Section~\ref{sec:case}-A with $\theta=-1$ unless otherwise stated. The unit locations and area boundaries here illustrate the sign changes in Theorem~\ref{thm:multi} at normal operating voltages. Let $A=\{1\}$, $B=\{2,\ldots,6\}$ and $C=\{7,\ldots,11\}$. With the microturbine at bus 11 off, units 1, 5, 6 and 7 are free, and voltages range from 374 to 385.5~V. Writing $d_{ij}:=\det B^{(ij)}/\det B_r$, we obtain $d_{AB}\approx2.845$ and $d_{AC}\approx-0.880$. With unit 11 running, $d_{AC}\approx0.094$.

The negative sign of $d_{AC}$ admits a physical interpretation. Consider the linearized power flow with the perturbation $S^\top\Delta V=\varepsilon b_{AC}$, where $b_{AC}=(-1,0,1)^\top$. By Theorem~\ref{thm:multi}(a), $d_{AC}=b_{AC}^\top P_3b_{AC} =\frac{\Delta\pi_C-\Delta\pi_A}{\varepsilon}$. For $\varepsilon=1$~V, voltages at buses 5 and 6 rise by 0.47 and 0.40~V. Area $B$ exports more to both neighbors, and bus 7 reduces its output by 6.9~kW. Prices fall by 1.37 and 0.49~EUR/MWh in $C$ and $A$, respectively. 

Links 1-2 and 1-7 carry shares $1-t$ and $t$. Exchanging the shares preserves $\spec K$ and the spanning tree weight $\tau(w)=t(1-t)$. However, $C_w/\det B_3=(1-t)d_{AB}+td_{AC}$ changes sign at $t^\star=\frac{d_{AB}}{d_{AB}-d_{AC}}\approx0.764$. At $\delta=0.1$, increasing $t$ from $0.1$ to $0.9$ changes $\max\Re\spec A_\delta$ from $-1.91\times10^{-3}$ to $+2.37\times10^{-3}\,\mathrm{s}^{-1}$, reversing the stability. At $t=t^\star$, changing only $\theta$ from $-1$ to $-3$ keeps $D_f$ Hurwitz and changes $\tfrac12\tr Z_2$ from $-0.219$ to $+0.663$. By Corollary~\ref{cor:three}(c), the equilibrium is locally exponentially stable in the first case and unstable in the second for sufficiently small $\delta>0$.
\end{example}

\begin{example}[Two-edge forests]\label{ex:four}
On the same feeder, restore the microturbine at bus 11 and switch off the one at bus 5. Keep $A$ and $B$ unchanged and set $C=\{7,\ldots,10\}$ and $D=\{11\}$. Each area has one free unit, at buses 1, 6, 7 and 11, respectively. Voltages range from 376.0 to 384.6~V. Links 1-7 and 6-11 each carry share $0.4$. The remaining share $0.2$ goes to link 1-2 in graph~1 or link 1-11 in graph~2. Both regional graphs are isomorphic paths with weights $(0.4,0.2,0.4)$ and identical Laplacian spectra. All six $d_{ij}$ are positive. 

By \eqref{eq:forest}, $k_v^3\chi_w(x/k_v)\approx x^3+c_2x^2+c_1x+0.598$, where $(c_2,c_1)$ equals $(1.796,0.793)$ in graph~1 and $(1.108,-0.107)$ in graph~2. The three two-edge forests give $c_1\approx0.16(-8.32)+0.08(15.60+\eta)$, where $\eta$ is the determinant ratio for merging $A,B,C$ in graph~1 ($10.95$) or $A,C,D$ in graph~2 ($-0.30$). Changing $c_2$ alone from $1.796$ to $1.108$ preserves the Hurwitz condition, since $1.108\times0.793>0.598$. Therefore, the sign change of $c_1$ is essential to the stability reversal. The full-order Jacobian is Hurwitz throughout $0<\delta\le10$ in graph~1 and has two right-half-plane eigenvalues throughout $0<\delta\le0.25$ in graph~2. In both examples, Routh tests in ball arithmetic certify Assumption~\ref{ass:H3} and the reported root counts.
\end{example}

\section{Slow Modes Under Price and Residual Feedback}
\label{sec:order}
Corollary~\ref{cor:two} gives a common stability criterion for $\theta\le0$. We now compare the slow time scales of both controllers for $r\ge2$.

\begin{theorem}[Scaling of the slow eigenvalues]
\label{thm:order}
Fix the electrical network, operating point, gains and a connected regional graph with shares independent of $\delta$. Suppose Assumption~\ref{ass:H3} holds at the chosen $\theta$ and $\det J\ne0$. Let $s_j(\delta)$, $j=1,\ldots,r-1$, denote the slow eigenvalues.
\begin{enumerate}
\item[(a)] Under price feedback ($\theta\ne0$), $s_j(\delta)=-\delta m_j+o(\delta)$, where the $m_j$ are the eigenvalues of $c_\theta(KG_\pi)|_Z$.
\item[(b)] Under residual feedback ($\theta=0$), $s_j(\delta)=\delta^2q_j+o(\delta^2)$, where the $q_j$ are the eigenvalues of $\bar c(KG_0^{-1}KG_\pi)|_Z$ for any positive $D$ and $W$.
\item[(c)] All $m_j$ and $q_j$ are nonzero. Hence $|s_j(\delta)|$ has exact order $\delta$ in (a) and $\delta^2$ in (b). If $\Re m_j>0$ for all $j$, the slow decay rate in (a) is $\delta\min_j\Re m_j+o(\delta)$. If $\Re q_j<0$ for all $j$, the rate in (b) is $\delta^2\min_j|\Re q_j|+o(\delta^2)$.
\item[(d)] For two areas, let Assumption~\ref{ass:H3} hold for both controllers with identical gains except for $\theta$. Then $\frac{s_\delta^{\rm price}}{s_\delta^{\rm res}}
=-\frac{\theta}{g_0\delta}\bigl(1+O(\delta)\bigr)$, where $g_0$ is defined in Corollary~\ref{cor:two}.
\end{enumerate}
\end{theorem}

\begin{proof}
Dividing $Z(\delta)$ by $\delta$ in Lemma~\ref{lem:slow}(c) and by $\delta^2$ in Lemma~\ref{lem:slow}(d) yields (a) and (b) by continuity of the eigenvalues. For (c), Theorem~\ref{thm:multi}(a) implies that $(KG_\pi)|_Z$ is nonsingular. Then all $m_j$ are nonzero. Since $\im K=Z$, $(KG_0^{-1}KG_\pi)|_Z =(KG_0^{-1})|_Z\,(KG_\pi)|_Z$. To establish invertibility of the first factor, let $x\in Z$ satisfy $KG_0^{-1}x=0$. Connectivity implies $G_0^{-1}x\in\operatorname{span}\{\one\}$. Since $\one^\top x=0$, we obtain $x^\top G_0^{-1}x=0$, which forces $x=0$ because $G_0\succ0$. Therefore, both factors are invertible on $Z$. The decay rates follow by taking $\min_j(-\Re s_j(\delta))$ in (a) and (b). For (d), dividing the two expansions in Corollary~\ref{cor:two} gives $\frac{s_\delta^{\rm price}}{s_\delta^{\rm res}} =\frac{-\delta c_\theta\phi} {\delta^2\bar c g_0\phi}\bigl(1+O(\delta)\bigr)$. The result follows from $\phi\ne0$ and $c_\theta=\theta\bar c$.
\end{proof}

The orders in part~(c) describe the magnitudes of the slow eigenvalues. Although each $m_j$ is nonzero, its real part may vanish. In this case, $\Re s_j=o(\delta)$, and higher-order terms determine the damping. If the total share of links across a cut in the regional graph tends to zero as $\delta\to0$, some leading coefficients may approach zero, altering the asymptotic orders. Section~\ref{sec:case} examines these predictions at finite $\delta$ and compares the controllers after retuning.

\section{Numerical Results and Discussion}
\label{sec:case}

We examine how the total inter-area weight $\delta$ affects dispatch recovery and how its allocation affects stability.

\subsection{Network and controller parameters}
\label{sec:feeder}
We adapt the CIGRE European low-voltage residential feeder~\cite{barsali2014benchmark,thurner2018pandapower} for islanded two-wire DC operation at 380\,V. Buses 1-11 correspond to R15, R14, R13, R12, R4, R5, \ldots, R10. The electrical network forms a fixed path $1-2-\cdots-11$ in all experiments. The first span is 30\,m long and the others 35\,m each. For length $\ell$ in km, loop resistance and inductance are $2\ell r$ and $2\ell x/(2\pi\,50)$. Per-conductor values $(r,x)$ in $\Omega$/km are
$(0.822,0.0847)$ for UG3 (buses 1-5) and $(0.162,0.0832)$ for UG1 (buses 5-11).

\begin{table}[!ht]
\centering
\caption{Loads and steady-state injections (kW per bus).
MT, FC and PV denote microturbines, fuel cells and photovoltaic units.}
\label{tab:case}
\footnotesize
\setlength{\tabcolsep}{2.7pt}
\begin{tabular*}{\columnwidth}
{@{\extracolsep{\fill}}lcrrrr@{}}
\toprule
&&&\multicolumn{3}{c}{Injection}\\[-1pt]
\cmidrule(l){4-6}
Bus & Unit & Load & Nominal & MT 11 off & MT 5 off\\
\midrule
1       & MT & 49.40 & 12.16 & 15.29 & 15.16\\
2, 4, 8 & FC & 0     & 30    & 30    & 30\\
3, 9    & PV & 0     & 0     & 0     & 0\\
5       & MT & 0     & 12.16 & 15.29 & 0\\
6       & MT & 0     & 12.16 & 15.29 & 15.16\\
7       & MT & 52.25 & 12.16 & 15.29 & 15.16\\
10      & FC & 33.25 & 30    & 30    & 30\\
11      & MT & 44.65 & 12.16 & 0     & 15.16\\
\bottomrule
\end{tabular*}
\end{table}

Constant-power loads total 179.55\,kW with zero PV output (Table~\ref{tab:case}). A trip sets the unit's schedule to zero but leaves its converter connected. Online MTs and FCs follow $R_i(\lambda)=\min\{30,\max\{0,(\lambda-h_i)/\alpha_i\}\}$ in kW. Using the bid parameters from~\cite{hatziargyriou2009quantification}, we model the hourly cost of producing $q$\,kW as $A_iq^2+B_iq$ euro cents. The cost pairs $(h_i,\alpha_i)$ in EUR/MWh and (EUR/MWh)/kW are $(43.7,0.20)$ for MTs and $(24.1,0.66)$ for FCs. The controller uses watts.

Each bus has a 30\,kW converter with $C_v=2$\,mF, $L_f=2$\,mH and $r_f=0.1\,\Omega$. For $f_V=30$\,Hz and $f_I=300$\,Hz, we set $K_{pv}=2\pi f_V C_v$, $K_{iv}=2\pi f_V K_{pv}$, $K_{pi}=2\pi f_I L_f$ and $K_{ii}=\pi f_I K_{pi}/2$. The secondary gains are $a=2\,\mathrm{s}^{-1}$, $b=2\times10^{-4}$\,(EUR/MWh)/(W\,s), $k_v=0.2\,\mathrm{s}^{-1}$, $k_p=5\times10^{-5}$\,V/(W\,s), $k_I=k_vk_p/2$ and $D=W=I$.

For the area partitions in Examples~\ref{ex:three} and~\ref{ex:four}, consecutive buses within each area communicate with unit edge weights. The inter-area links have total weight $\delta$. The nominal case uses the three areas of Example~\ref{ex:three}, with links 1-2 (A-B) and 6-7 (B-C) each carrying weight $\delta/2$. The electrical feeder and alternative inter-area communication links are shown in Section~\ref{sec:topology}. At peak demand with MTs online, all FCs operate at capacity. The price is 46.13\,EUR/MWh, losses are 1.27\,kW and voltages are 375.9-384.9\,V.

\subsection{Effect of direct price feedback}
\label{sec:performance}\label{sec:fair}

\begin{table}[!b]
\centering
\caption{Decay-rate ratios relative to residual feedback alone
($\theta=0$). The numerator uses $\theta=-1$ for fixed gains
and $\theta\in[-5,0]$ for retuned gains.}
\label{tab:rates}
\footnotesize
\setlength{\tabcolsep}{2.6pt}
\begin{tabular*}{\columnwidth}{@{\extracolsep{\fill}}lrrrrr@{}}
\toprule
Total weight $\delta$ & $10^{-3}$ & $10^{-2}$ & $0.1$ & $1$ & $10$\\
\midrule
Fixed gains & 5025 & 510 & 59.1 & 15.5 & 11.7\\
Retuned & 1994 & 101.8 & 6.78 & 2.87 & 2.13\\
Wider $k_I$ range & 791.7 & 86.82 & 13.45 & 4.52 & 2.59\\
\bottomrule
\end{tabular*}
\end{table}

We compare direct price feedback ($\theta=-1$) with residual feedback alone ($\theta=0$) in~\eqref{eq:law}. At the nominal equilibrium, $\max_i\Lambda_i\simeq0.00288$ implies $\det J>0$ by Theorem~\ref{thm:cert}(b). The transversal margins $-\max\Re\operatorname{spec}D_f$ are 0.0621 and 0.0551\,$\mathrm{s}^{-1}$, respectively.

\begin{figure}[!tb]
\centering
\includegraphics[width=\columnwidth]{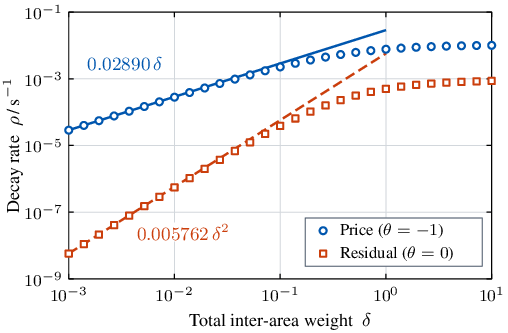}
\caption{Nominal decay rates from the 86-dimensional restricted Jacobian (symbols) and the leading terms in Theorem~\ref{thm:order} (lines).}
\label{fig:sweep}
\end{figure}

\begin{figure}[!b]
\centering
\includegraphics[width=\columnwidth]{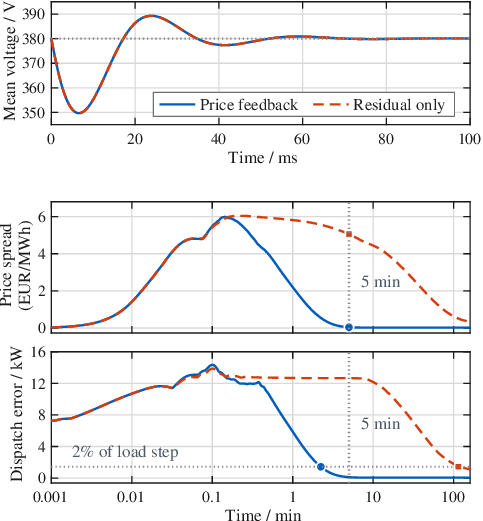}
\caption{Load step of 71.82\,kW at $\delta=0.05$. Mean voltages nearly coincide over the first 100\,ms. Vertical lines mark 5\,min. Symbols mark final entry into the 2\% band relative to the step.}
\label{fig:step}
\end{figure}

On $\mathbf{1}^{\top}\Delta\chi=0$, both linearizations are Hurwitz at all 29 sampled weights from $10^{-3}$ to $10$ (Fig.~\ref{fig:sweep}). As $\delta\to0$, Theorem~\ref{thm:order} gives the leading terms of the decay rate $\rho=-\max\Re\operatorname{spec}A_\delta$ as $0.02890\delta$ and $0.005762\delta^2$ in $\mathrm{s}^{-1}$. The first eight points ($10^{-3}\leq\delta\leq10^{-2}$) give log-log slopes of 0.990 and 1.984. At $\delta=0.05$, the rate ratio rounds to 109 at all 15 load levels from 70\% to 140\% of peak demand.

For each $\delta$, we maximize $\rho$ separately for $\theta\in[-5,0]$ and $\theta=0$ by differential evolution (seeds 137 and 431, 80 candidates, 160 generations per seed). We vary $b,k_v,k_p,k_I,D_{ii},W_{ii}$ from $0.1$ to $10$ times nominal and require a transversal margin of at least $0.04\,\mathrm{s}^{-1}$. Table~\ref{tab:rates} reports the ratio of the best rates found for the two controllers. At $\delta=10^{-3}$, widening only the $k_I$ range to $[0.01,100]$ times nominal reduces this ratio from about $1994$ to $792$.

With nominal gains, loads rise from 60\% to 100\% of peak demand (Fig.~\ref{fig:step}). All five MTs leave their lower limits and all four FCs reach capacity. At $\delta=0.05$, both mean voltages stay within 1\,mV of 380\,V after 20\,s. At 5\,min, price feedback reduces the price spread $\max_i\lambda_i-\min_i\lambda_i$ from 5.052 to 0.039\,EUR/MWh and the dispatch error $E=\max_i|v_i i_{f,i}-p_i^+|$ from 12.585 to 0.114\,kW, where $p^+$ is the new dispatch. We define the settling time as the final entry of $E$ into the 2\% band $E\leq1.4364\,\mathrm{kW}$, relative to the load step. With price feedback, the settling time falls from 114.55 to 2.23\,min at $\delta=0.05$ and from 169.6 to 26.3\,s at $\delta=1$.

\subsection{Communication topology and stability}
\label{sec:topology}\label{sec:radial}
\begin{figure}[!b]
\centering
\includegraphics[width=\columnwidth]{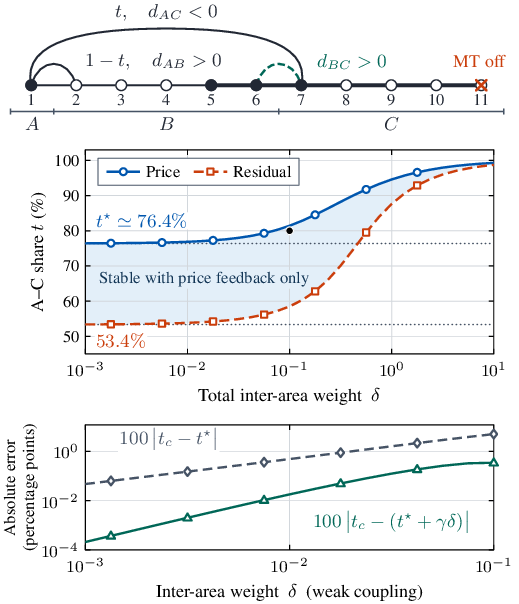}
\caption{Unit 11 off. The dashed B-C link replaces A-C in the 90\% test. Stable samples lie below each boundary. Dotted lines show limiting shares. The dot marks $(\delta,t)=(0.1,0.8)$. Errors are for price feedback.}
\label{fig:boundary}
\end{figure}

In Section~\ref{sec:performance}, A-B and B-C shared $\delta$ equally. We now fix the equilibrium after unit 11 trips (Example~\ref{ex:three}) and assign shares $1-t$ and $t$ to A-B (1-2) and A-C (1-7). In the diagram at the top of Fig.~\ref{fig:boundary}, the horizontal line represents the fixed electrical feeder, and the arcs denote inter-area communication links. For each of 33 logarithmically spaced weights from $10^{-3}$ to $10$, we locate the stability boundary for each controller by finding the zero crossing of $\max\Re\operatorname{spec}A_\delta$ as $t$ increases.

For $\theta=0$, the second-order matrix in Theorem~\ref{thm:order}(b) has zero trace at $t\simeq0.534$. For $\theta=-1$, the sign change of $C_w$ gives the limiting share $t^\star\simeq0.764$
(Corollary~\ref{cor:three}). Solving $\operatorname{tr}Z(\delta,t_c)=0$ near $t^\star$ gives
\[ t_c=t^\star+\gamma\delta+O(\delta^2),\qquad \gamma=-\frac{\operatorname{tr}Z_2(t^\star)} {\partial_t\operatorname{tr}Z_1(t^\star)}\simeq0.470 .\]

Over nine weights from $10^{-3}$ to $10^{-2}$, the correction reduces the maximum boundary error from 0.488 to 0.018 percentage points (Fig.~\ref{fig:boundary}). At $\delta=0.1$, the corrected boundary is 0.811, compared with 0.814 ($\theta=-1$) and 0.585 ($\theta=0$) in the full model. At $t=0.8$, only price feedback stabilizes the equilibrium.

\begin{figure}[!tb]
\centering
\includegraphics[width=\columnwidth]{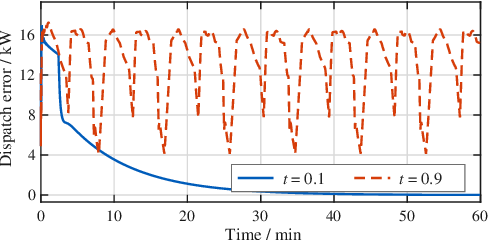}
\caption{First hour after unit 11 trips at $\theta=-1$ and $\delta=0.1$. Both runs start at the same equilibrium with the A-B and A-C weights interchanged.}
\label{fig:outage}
\end{figure}

The two allocations in Fig.~\ref{fig:outage} have identical regional Laplacian spectra. At $t=0.1$, $E$ falls to 0.36\,kW at 30\,min and 0.012\,kW at 60\,min. For $t=0.9$, oscillations persist for four hours and $E$ reaches 17.23\,kW.

Since $d_{AC}<0<d_{BC}$, we keep 10\% on A-B and move 90\% from A-C to B-C (6-7). This preserves the regional Laplacian spectrum but raises $C_w/\det B_3$ from $-0.507$ to $3.653$. For $\theta=-1$, Corollary~\ref{cor:three} therefore predicts that replacing A-C with B-C restores stability for sufficiently small $\delta>0$. At $\delta=0.1$, the spectral abscissa of $A_\delta$ shifts from $+2.37\times10^{-3}$ to $-1.20\times10^{-3}\,\mathrm{s}^{-1}$. With B-C, the equilibrium is locally stable at all 33 sampled weights from $10^{-3}$ to 10, versus 12 for A-C.

For the four-area graphs in Example~\ref{ex:four} at $\delta=0.01$, the first-order spectral abscissa estimates are $(-3.29,+4.41)\times10^{-4}\,\mathrm{s}^{-1}$, compared with $(-3.30,+3.96)\times10^{-4}\,\mathrm{s}^{-1}$ in the full model.

\subsection{Discussion}
\label{sec:discussion}
Mean voltage recovers before regional prices agree (Fig.~\ref{fig:step}). Direct feedback uses price differences to drive the secondary integrators even when power residuals are small. Reusing prices exchanged for consensus avoids extra states and messages. On this feeder, the decay rate improves from order $\delta^2$ to order $\delta$ as $\delta\to0$ (Theorem~\ref{thm:order}). At $\delta=0.05$, settling is faster despite a higher peak $E$ (14.34 versus 13.86\,kW). Retuning reduces the rate gap, but the ratios depend on search ranges and budgets.

At $\delta=0.1$, replacing A-C with B-C changes stability while preserving $\det J$ and the regional Laplacian spectrum. Theorem~\ref{thm:multi} separates communication weights from power-flow determinant ratios. At a fixed operating point and partition, one set of ratios suffices to screen links. Since $d_{AB}>0$ and $d_{BC}\simeq3.743>0$, Corollary~\ref{cor:three} guarantees local stability at $\theta=-1$ for each fixed positive split between these links and sufficiently small $\delta$. The ratios should be rechecked after outages. In Example~\ref{ex:three}, tripping unit 11 reverses the sign of $d_{AC}$. In Example~\ref{ex:four}, two-edge forests explain the stability reversal despite six positive pairwise ratios.

The weak-communication analysis is local and assumes that the fast dynamics are stable. After the load step, MTs leave their lower limits and FCs reach capacity. Only scheduled power is capped at 30\,kW. The tests cannot guarantee stability between sampled weights. Asymmetric packet losses can disrupt conservation of $\mathbf{1}^{\top}\chi$ and shift the equilibrium mean voltage.

\section{Conclusion}
\label{sec:concl}
By feeding price differences directly into its integrators, our distributed secondary voltage controller changes the time scale of regional coordination while preserving economic equilibria. Under the assumptions of Theorem~\ref{thm:order}, the slow eigenvalue magnitudes are of order $\delta$ with price feedback and of order $\delta^2$ with residual feedback alone as $\delta\to0$.

At any communication strength, the determinant identity restricts the sign of $\det J$ compatible with local exponential stability. Yet reallocating link weights can change stability without altering $\det J$ or the regional Laplacian spectrum. Under weak inter-area communication, the forest expansion in Theorem~\ref{thm:multi} separates each forest's product of link weights from the economic power-flow determinant ratio for the partition it induces. Therefore, these determinant ratios can  guide the joint selection of communication links and their weights at a given operating point.

\appendix[Proofs]
We write $\Delta$ for increments at the equilibrium and use $\det\left[\begin{smallmatrix}X&b\\c^\top&0\end{smallmatrix}\right]=-c^\top\adj(X)\,b$.

\subsection{Proof of Theorem~\ref{thm:index}}
\label{app:index}
Let $q=n-r$ and write $\Delta\chi=U_0\xi$ on the invariant subspace $S^\top\Delta\chi=0$. Partition the closed-loop Jacobian according to the circuit states $x_p$ and controller coordinates $(\Delta\lambda,\Delta w,\xi)$ as $A=\left[\begin{smallmatrix}A_{pp}&A_{pc}\\A_{cp}&A_{cc}\end{smallmatrix}\right]$. By Lemma~\ref{lem:circuit}, $A_{pp}$ is nonsingular. Taking the Schur complement of $-A_{pp}$ in $-A$ gives $\det(-A)=d_f\det\mathcal M_c$ with $\mathcal M_c:=-A_{cc}+A_{cp}A_{pp}^{-1}A_{pc}$. Substituting  $\Delta v=\Delta w$ and $\Delta e=H\Delta w-\Sigma\Delta\lambda$ into the linearized \eqref{eq:law} and projecting the integral onto $\operatorname{im}U_0$ yields the negative Jacobian
\[
\mathcal M_c=
\begin{bmatrix}
aL+bD\Sigma & -bDH & 0\\
-k_pLW\Sigma & k_vI+k_pLWH & U_0\\
k_IU_0^\top L(W\Sigma+\tfrac ab\theta I)
&-k_IU_0^\top LWH&0
\end{bmatrix}.
\]
Denote the block rows of $\mathcal M_c$ by $\mathcal R_1,\mathcal R_2,\mathcal R_3$. Since $\Gamma D=W$, the row operation $\mathcal R_3\leftarrow\mathcal R_3 -\frac{k_I}{b}U_0^\top L\Gamma\mathcal R_1$ gives $\mathcal R_3=
\begin{bmatrix}
-\frac{ak_I}{b}U_0^\top L(\Gamma L-\theta I)
&0&0
\end{bmatrix}$. Let $T=S(S^\top S)^{-1/2}$ and $O=[T,U_0]$, so that $O$ is orthogonal. Exchange the first two block columns and negate the first block row. Then postmultiply the second block column by $O$ and premultiply the second block row by $O^\top$. Each pair of operations preserves the determinant. With $LT=0$ and $T^\top U_0=0$, the resulting matrix takes the form
$\left[\begin{smallmatrix}
bDH & -bD\Sigma T & \ast & 0\\
k_vT^\top & 0 & 0 & 0\\
\ast & \ast & \ast & I_q\\
0 & 0 & -\tfrac{ak_I}{b}Q_\theta & 0
\end{smallmatrix}\right]$, where $Q_\theta:=U_0^\top L(\Gamma L-\theta I)U_0$. Expanding along the last $q$ columns, the cofactor sign $(-1)^{q^2}$ cancels the factor $(-1)^q$ from the negative block. Hence $\det\mathcal M_c=
\left(\frac{ak_I}{b}\right)^q
\det Q_\theta\det\mathcal Y$, where
$\mathcal Y=
\left[\begin{smallmatrix}
bDH & -bD\Sigma T\\
k_vT^\top & 0
\end{smallmatrix}\right]$. Factoring out $bD$ and $k_vI_r$ and using $S^\top S=\diag(n_1,\ldots,n_r)$ gives $\det\mathcal Y =b^nk_v^r\det D
\det \left[\begin{smallmatrix} H&-\Sigma T\\
T^\top&0\end{smallmatrix}\right] =b^nk_v^r\det D\,
\frac{\det B_r}{\prod_{j=1}^r n_j}$. Next, since $LU_0=U_0\tilde L$, $Q_\theta=(U_0^\top L\Gamma U_0-\theta I_q)\tilde L$. The block decomposition $O^\top L\Gamma O=
\left[\begin{smallmatrix}
0&0\\
\ast&U_0^\top L\Gamma U_0
\end{smallmatrix}\right]$ shows that the eigenvalues of $U_0^\top L\Gamma U_0$ are the positive eigenvalues $\mu_1,\ldots,\mu_q$ of $L\Gamma$. Thus, $\det Q_\theta=\det\tilde L \prod_{j=1}^{n-r}(\mu_j-\theta)$. Combining these expressions and using $q=n-r$
proves \eqref{eq:index}. For a connected graph, $\det B_1=n\det J$ yields \eqref{eq:index1}.
\hfill$\blacksquare$

\subsection{Proofs of Lemma~\ref{lem:slack} and Theorem~\ref{thm:cert}}\label{app:cert}
\emph{Lemma~\ref{lem:slack}.} (a) By linearity in the last column of $J$ and $c_i$ in \eqref{eq:ci}, we obtain $n\det J=\one^\top\adj(H)\Sigma\one =\sum_{i=1}^{n}\sigma_i c_i$. (b) Both sides of the equation in (b) have off-diagonal entries $-g_{kl}$. For the diagonal entries, the definitions of $\hat g_{kl}$ and $\hat\rho_k$ give $V_k^2(\hat L_{kk}-\hat\rho_k)=\sum_l g_{kl}
\frac{V_k^2-(V_k-V_l)^2}{V_kV_l}=\sum_l g_{kl}\left(2-\frac{V_l}{V_k}\right)=M_{kk}$. (c) Permute the bus rows and columns in \eqref{eq:ci} to place bus $i$ last among the buses. Expanding along the last column and using $H=\diag(V)M$ yields $c_i=\frac{\prod_k V_k}{V_i}\det\left[\begin{smallmatrix}M_{(i)} & -y_i\\\one^\top & 1\end{smallmatrix}\right]=\frac{\prod_k V_k}{V_i}\left[\det M_{(i)}+\one^\top\adj(M_{(i)})y_i\right]$. The second equality follows from the bordered determinant identity and remains valid for singular $M_{(i)}$. Since $M_{(i)}$ has nonpositive off-diagonal entries, $M_{(i)}\succ0$ makes it a nonsingular $M$-matrix, so $M_{(i)}^{-1}y_i\geq0$ and hence $c_i>0$. (d) At a flat voltage profile $V=\nu\one$, we have $YV=0$ and $H=\nu Y$. By the matrix-tree theorem, $\adj(H)=\nu^{n-1}\adj(Y)=\nu^{n-1}\tau(Y)\one\one^\top$. Substituting into \eqref{eq:ci} and applying (a) yields $\det J=\nu^{n-1}\tau(Y)\one^\top\Sigma\one$.

\emph{Theorem~\ref{thm:cert}.} (a) Since the electrical grid is connected, $\hat L_{(i)}\succ0$. Let $\mathcal R=\diag(\hat\rho_{(i)})$ and define $\mathcal Q:=\hat L_{(i)}^{-1/2}\mathcal R\hat L_{(i)}^{-1/2}\succeq0$. Since $\mathcal Q$ is similar to $\hat L_{(i)}^{-1}\mathcal R$, $\vartheta_i=\lambda_{\max}(\mathcal Q)$. By Lemma~\ref{lem:slack}(b), $M_{(i)}$ is congruent to $\hat L_{(i)}-\mathcal R$ and hence to $I-\mathcal Q$. Consequently,$M_{(i)}\succ0\Longleftrightarrow I-\mathcal Q\succ0\Longleftrightarrow\vartheta_i<1$. Let $\hat R_{mi}$ be the effective resistance between buses $m$ and $i$ with conductances $\hat g_{kl}$. Grounding bus $i$ gives $(\hat L_{(i)}^{-1})_{mm}=\hat R_{mi}$ for $m\neq i$. Applying the trace bound and grouping terms by line gives $\vartheta_i\leq\tr\mathcal Q=\sum_{m\neq i}\hat R_{mi}\hat\rho_m=\sum_{\text{lines }kl}P_{kl}\left(\frac{\hat R_{ki}}{V_k^3V_l}+\frac{\hat R_{li}}{V_l^3V_k}\right)$. Since $\hat g_{kl}\geq g_{kl}/v_{\max}^2$, Rayleigh monotonicity implies $\hat R_{mi}\leq v_{\max}^2R_{mi}$. With $V_k^3V_l\geq v_{\min}^4$, we establish \eqref{eq:Lambda}. (b) By part (a) and Lemma~\ref{lem:slack}(c), $\vartheta_i<1$ implies $c_i>0$. Since $\sigma_i\geq0$ for all $i$ and at least one unit is free, Lemma~\ref{lem:slack}(a) gives $\det J=\frac{1}{n}\sum_{i=1}^{n}\sigma_i c_i>0$. The sufficient condition $\Lambda_i<1$ follows directly from $\vartheta_i\leq\Lambda_i$.\hfill$\blacksquare$

\subsection{Proof of Lemma~\ref{lem:slow}}\label{app:slow}
On the invariant subspace $\mathcal X=\{x:\one^\top\Delta\chi=0\}$, define $\mathcal Zx:=S^\top\Delta\chi$ and write $A_\delta=A_0+\delta A_1$, where $A_1$ collects the terms involving $L_1$. (a) Since $S^\top L_0=0$, we have $\mathcal ZA_0=0$, which implies $\im A_0\subseteq\ker\mathcal Z$. By Assumption~\ref{ass:H3}, the restriction $D_f=A_0|_{\ker\mathcal Z}$ is invertible and hence maps $\ker\mathcal Z$ onto itself. Hence $\im A_0=\ker\mathcal Z$, and $\mathcal X=\ker\mathcal Z\oplus\ker A_0$. Since $\mathcal Z$ maps $\mathcal X$ onto $Z$, zero is semisimple with multiplicity $r-1$, and the remaining spectrum is that of $D_f$. Define $R_0=(\mathcal Z|_{\ker A_0})^{-1}$. For $x=R_0z$, let $y=L_0\Delta\lambda\in\ker S^\top$. The price and integral equations in \eqref{eq:law} yield $\Delta e=\frac{a}{b}D^{-1}y$, and $(L_0\Gamma-\theta I)y=0$. As shown in Appendix~\ref{app:index}, the eigenvalues of $L_0\Gamma$ restricted to $\ker S^\top$ are its positive eigenvalues. Since $\theta\notin\spec^+(L_0\Gamma)$, we obtain $y=0$. Thus $\Delta e=0$ and $\Delta\lambda=S\Delta\pi$. By Lemma~\ref{lem:circuit} and the voltage reference equation, $H\Delta v=\Sigma S\Delta\pi$ and $\Delta\chi=-k_v\Delta v$. Hence $B_r\left[\begin{smallmatrix}\Delta v\\ \Delta\pi\end{smallmatrix}\right]=\left[\begin{smallmatrix}0\\-z/k_v\end{smallmatrix}\right]$, and $\Delta\pi=G_\pi z$.
(b) Choose $\beta>0$ such that $\spec D_f\subset\{\Re s<-2\beta\}$. Since the link shares sum to one, $A_1$ is uniformly bounded. By continuity, there exists $\delta_0>0$, independent of the shares, such that for $|\delta|<\delta_0$, the circle $|s|=\beta$ encloses exactly $r-1$ eigenvalues of $A_\delta$, while the others satisfy $\Re s<-\beta$. The Riesz projection $P(\delta)=\frac{1}{2\pi\mathrm i}\oint_{|s|=\beta}(sI-A_\delta)^{-1}\,\mathrm ds$ is analytic in $\delta$ and the shares, and real for real $\delta$. Since $\mathcal ZP(0)R_0=I_Z$, we define, for sufficiently small $|\delta|$, $R(\delta):=P(\delta)R_0 \bigl(\mathcal ZP(\delta)R_0\bigr)^{-1}$. Then $\mathcal ZR=I_Z$ and $\im R=\im P$. Since this subspace is invariant under $A_\delta$, there exists a unique operator $Z(\delta):Z\to Z$ such that $A_\delta R(\delta)=R(\delta)Z(\delta)$. Premultiplying by $\mathcal Z$ and using $\mathcal ZA_0=0$ gives $Z(\delta)=\mathcal ZA_\delta R(\delta)=\delta\mathcal ZA_1R(\delta)$. Thus $\dot z=Z(\delta)z$ on the invariant subspace, and $\spec Z(\delta)$ contains the enclosed eigenvalues. (c) Expand $R(\delta)=R_0+\delta R_1+O(\delta^2)$, and $Z(\delta)=\delta Z_1+\delta^2Z_2+O(\delta^3)$. By part~(b), $Z_1=\mathcal ZA_1R_0$. For any $x\in\mathcal X$, the integral equation yields $\mathcal ZA_1x=k_IS^\top L_1\left(W\Delta e-\frac{a}{b}\theta\Delta\lambda\right)$. For $x=R_0z$, part~(a) gives $\Delta e=0$ and $\Delta\lambda=SG_\pi z$. Then, $Z_1z=-\frac{ak_I\theta}{b}S^\top L_1SG_\pi z=-c_\theta KG_\pi z$. (d) Substitute the expansions in part (c) into $A_\delta R=RZ(\delta)$, $\mathcal ZR=I_Z$ and $Z(\delta)=\delta\mathcal ZA_1R$. Matching coefficients gives
\begin{equation}\label{eq:R1}
A_0R_1+A_1R_0=R_0Z_1,\ \mathcal ZR_1=0, \ Z_2=\mathcal ZA_1R_1.
\end{equation}
For $\theta=0$, $Z_1=0$. Let $x_j=R_jz$ for $j=0,1$. Using $\Delta e_0=0$ and $\Delta\lambda_0=SG_\pi z$ from (a), the $L_1$ terms in the linearization of
\eqref{eq:law} give $A_1R_0z=
\left[\begin{smallmatrix}0\\-aL_1\Delta\lambda_0\\-k_pL_1W\Delta e_0\\k_IL_1W\Delta e_0\end{smallmatrix}\right]=\left[\begin{smallmatrix}0\\-aL_1SG_\pi z\\0\\0\end{smallmatrix}\right]$. The integral and price rows of $A_0x_1=-A_1R_0z$ thus give $L_0W\Delta e_1=0$, and $-aL_0\Delta\lambda_1+bD\Delta e_1=aL_1SG_\pi z$. Since $\ker L_0=\im S$, we have $W\Delta e_1=S\eta$ for some $\eta\in\R^r$. Premultiplying the second by $S^\top$ and using $S^\top L_0=0$ gives $bG_0\eta=aKG_\pi z$, where $G_0=S^\top DW^{-1}S$.
With \eqref{eq:R1}, we have $Z_2z=k_IS^\top L_1W\Delta e_1=k_IK\eta=\bar cKG_0^{-1}KG_\pi z$.
\hfill$\blacksquare$

\subsection{Proofs of Theorem~\ref{thm:multi} and Corollary~\ref{cor:three}}\label{app:multi}
\emph{Theorem~\ref{thm:multi}.} (a) Let $C\in\R^{r\times(r-|F|)}$ be the indicator matrix of the connected areas of a forest $F$, so that $S_{\pp(F)}=SC$. Choose one root per component and collect the corresponding unit vectors in $R_F\in\R^{r\times(r-|F|)}$, following the column order of $C$. Set $T=[N_F,R_F]$. Expanding $\det T$ along the root columns and successively deleting leaves gives $|\det T|=1$. Since $T^\top C=\left[\begin{smallmatrix}0\\I\end{smallmatrix}\right]$, the last $r-|F|$ columns of $T^{-\top}$ form $C$. Let $M=\diag(I_n,T)$ and $\widehat B:=M^{-1}B_rM^{-\top}=\left[\begin{smallmatrix}H&-\Sigma S T^{-\top}\\T^{-1}S^\top&0 \end{smallmatrix}\right]=\left[\begin{smallmatrix}H&\ast&-\Sigma SC\\\ast&0&0\\C^\top S^\top&0&0\end{smallmatrix}\right]$. Deleting the rows and columns indexed by $n+1,\ldots,n+|F|$ leaves $B_{\pp(F)}$. The same indices in $\widehat B^{-1}=M^\top B_r^{-1}M$ select $N_F^\top P_rN_F$. Jacobi's complementary-minor identity then gives $\det(N_F^\top P_rN_F) =\frac{\det B_{\pp(F)}}{\det\widehat B} =\frac{\det B_{\pp(F)}}{\det B_r}$. Since $\im(KG_\pi)\subseteq Z$, the full characteristic polynomial has an additional factor $\mu$, i.e., $\det(\mu I_r-KG_\pi)=\mu\chi_w(\mu)$. Using $K=N_E\diag(w)N_E^\top$ and $G_\pi=-P_r/k_v$, Sylvester's determinant identity and the principal-minor expansion give, for $\mu\ne0$, $\mu\chi_w(\mu)=\det(\mu I_r-KG_\pi)=\mu^r\det(I_{|E|}+(k_v\mu)^{-1}\diag(w)N_E^\top P_rN_E)=\mu^r\sum_{F\subseteq E}(k_v\mu)^{-|F|}w^F\det(N_F^\top P_rN_F)$. Substituting the determinant ratio gives \eqref{eq:forest}. Only spanning trees contribute to the constant term, giving $\det B_r\,\chi_w(0) =k_v^{1-r}\tau(w)n\det J$. $(KG_\pi)|_Z$ is nonsingular if and only if $\det J\ne0$.
(b) For $\theta<0$, \eqref{eq:Brsign} gives $\det B_r>0$. By Lemma~\ref{lem:slow}, $\delta^{-1}Z(\delta)\to |c_\theta|(KG_\pi)|_Z$ as $\delta\to0^+$, while the remaining eigenvalues satisfy $\Re s<-\beta$. The stability and instability follow by continuity of the eigenvalues. If all roots of $\chi_w$ lie in the closed left half-plane, then all its coefficients are nonnegative. Hence a negative coefficient implies instability. Since $\det J\ne0$, nonnegativity of the constant term and the coefficient of $\mu^{r-2}$ in \eqref{eq:forest} requires $\det J>0$ and $\sum_e w_e\det B^{(e)}\ge0$.
(c) Fix a nonempty forest $F\subseteq E$ with $m$ edges. Assign weight $1$ to each edge in $F$ and $\varepsilon>0$ to each remaining edge in $E$, then normalize the weights to sum to one. As $\varepsilon\to0^+$, only $F$ contributes to the coefficient of $\mu^{r-1-m}$ in \eqref{eq:forest}. Hence $\frac{1}{(mk_v)^m}\det B_{\pp(F)}\ge0$. For $F=\emptyset$, the claim follows from $\det B_r>0$. For sufficiency, let $\tilde K=U_r^\top KU_r$ and $\tilde G=U_r^\top G_\pi U_r$. Connectivity gives $\tilde K\succ0$. In the basis $U_r$, $(KG_\pi)|_Z$ is represented by $\tilde K\tilde G$, which is similar to $\tilde K^{1/2}\tilde G\tilde K^{1/2}$. Under $U_r^\top\sym(-G_\pi)U_r\succ0$, we have $\sym(\tilde K^{1/2}\tilde G\tilde K^{1/2}) =\tilde K^{1/2}\sym(\tilde G)\tilde K^{1/2}\prec0$. Thus $\chi_w$ is Hurwitz. Finally, every partition $\pp$ is induced by a forest $F$ of the complete graph. Since $N_F$ has independent columns in $Z$ and $P_r=-k_vG_\pi$, the sufficient condition implies $\sym(N_F^\top P_rN_F)\succ0$. Hence $\det(N_F^\top P_rN_F)>0$, and part~(a) gives $\det B_\pp>0$. \hfill$\blacksquare$

\emph{Corollary~\ref{cor:three}.}
For $r=3$, the empty forest, single edges and spanning trees in \eqref{eq:forest} give $\det B_3\,\chi_w(\mu) =\det B_3\,\mu^2+\frac{C_w}{k_v}\mu+\frac{n\tau(w)\det J}{k_v^2}$. Lemma~\ref{lem:slow}, $M(\delta):=Z(\delta)/\delta$ extends analytically to $M(0)=Z_1=-c_\theta(KG_\pi)|_Z$. Its eigenvalues $s_\pm(\delta)/\delta$ therefore converge to $-c_\theta\mu_\pm$. For distinct roots, these eigenvalues depend analytically on $\delta$, yielding an $O(\delta^2)$ remainder in $s_\pm(\delta)$.
Comparing coefficients gives $\tr Z_1=c_\theta C_w/(k_v\det B_3)$, and $\det Z_1=c_\theta^2n\tau(w)\det J/(k_v^2\det B_3)$. Since $c_\theta<0$ and $\det B_3>0$ by \eqref{eq:Brsign}, case~(a) gives $\tr Z_1<0<\det Z_1$, so $Z_1$ is Hurwitz. In case~(b), $\det Z_1<0$ or $\tr Z_1>0$, implying at least one eigenvalue with positive real part. The conclusions follow by continuity and Lemma~\ref{lem:slow}(b).
In case~(c), $\tr Z_1=0$ and $\det Z_1=\omega^2>0$. Hence $s_\pm=\pm\mathrm{i}\delta\omega+O(\delta^2)$. The slow pair remains nonreal for small $\delta>0$, so its real part is half the trace, $\Re s_\pm=\tfrac12\tr Z(\delta) =\tfrac12\delta^2\tr Z_2+O(\delta^3)$. To compute $Z_2$, recall from \eqref{eq:R1} that $\mathcal ZR_1=0$ and $A_0R_1=R_0Z_1-A_1R_0$. Since $D_f=A_0|_{\ker\mathcal Z}$ is invertible, $R_1=D_f^{-1}(R_0Z_1-A_1R_0)$, and $Z_2=\mathcal ZA_1R_1$. Thus the sign of $\tr Z_2$ determines stability whenever $\tr Z_2\ne0$.
Finally, along the $C^1$ path $w(t)$, define $f(\delta,t):=\tr M(\delta,t)$. By Lemma~\ref{lem:slow}, $f$ is $C^1$ and $f(0,t)=\frac{c_\theta C_{w(t)}}{k_v\det B_3}$. A simple zero of $C_{w(t)}$ at $t^\star$ gives $f(0,t^\star)=0$ and $\partial_t f(0,t^\star)\ne0$. The implicit function theorem yields a curve $t_c(\delta)=t^\star+O(\delta)$ along which $f=0$. The discriminant $f^2-4\det M$ is negative at $(0,t^\star)$ and remains negative nearby. Hence $\Re s_\pm=\delta f/2$ and $\partial_t\Re s_\pm=\delta\,\partial_t f/2\ne0$ at $t=t_c(\delta)$ for sufficiently small $\delta>0$.
\hfill$\blacksquare$


\bibliographystyle{IEEEtran}
\bibliography{references}

@article{binetti2014distributed,
  title={Distributed consensus-based economic dispatch with transmission losses},
  author={Binetti, Giulio and Davoudi, Ali and Lewis, Frank L and Naso, David and Turchiano, Biagio},
  journal={IEEE Transactions on Power Systems},
  volume={29},
  number={4},
  pages={1711--1720},
  year={2014},
  publisher={IEEE}
}

@article{xing2019consensus,
  title={Consensus-based distributed approach to lossy economic power dispatch of distributed energy resources},
  author={Xing, Hao and Zeng, Pingliang and Mou, Yuting and Wu, Qiuwei},
  journal={International Transactions on Electrical Energy Systems},
  volume={29},
  number={7},
  pages={e12041},
  year={2019},
  publisher={Wiley Online Library}
}

@article{zhang2012convergence,
  title={Convergence analysis of the incremental cost consensus algorithm under different communication network topologies in a smart grid},
  author={Zhang, Ziang and Chow, Mo-Yuen},
  journal={IEEE Transactions on power systems},
  volume={27},
  number={4},
  pages={1761--1768},
  year={2012},
  publisher={IEEE}
}

@article{cherukuri2015distributed,
  title={Distributed generator coordination for initialization and anytime optimization in economic dispatch},
  author={Cherukuri, Ashish and Cort{\'e}s, Jorge},
  journal={IEEE Transactions on Control of Network Systems},
  volume={2},
  number={3},
  pages={226--237},
  year={2015},
  publisher={IEEE}
}

@article{tucci2018stable,
  title={Stable current sharing and voltage balancing in DC microgrids: A consensus-based secondary control layer},
  author={Tucci, Michele and Meng, Lexuan and Guerrero, Josep M and Ferrari-Trecate, Giancarlo},
  journal={Automatica},
  volume={95},
  pages={1--13},
  year={2018},
  publisher={Elsevier}
}

@article{cucuzzella2018robust,
  title={A robust consensus algorithm for current sharing and voltage regulation in DC microgrids},
  author={Cucuzzella, Michele and Trip, Sebastian and De Persis, Claudio and Cheng, Xiaodong and Ferrara, Antonella and Van Der Schaft, Arjan},
  journal={IEEE Transactions on Control Systems Technology},
  volume={27},
  number={4},
  pages={1583--1595},
  year={2018},
  publisher={IEEE}
}

@article{moayedi2016unifying,
  title={Unifying distributed dynamic optimization and control of islanded DC microgrids},
  author={Moayedi, Seyedali and Davoudi, Ali},
  journal={IEEE Transactions on Power Electronics},
  volume={32},
  number={3},
  pages={2329--2346},
  year={2016},
  publisher={IEEE}
}

@article{zaery2024consensus,
  title={Consensus-based economic dispatch for DC microgrids incorporating realistic cyber delays},
  author={Zaery, Mohamed and Abouzeid, Said I and Hussain, SM Suhail and Abido, Mohammad A},
  journal={Alexandria Engineering Journal},
  volume={107},
  pages={972--984},
  year={2024},
  publisher={Elsevier}
}

@article{zhao2025distributed,
  title={Distributed resilient secondary control strategy considering economic dispatch for dc microgrids: A dynamic event-triggered mechanism},
  author={Zhao, Daduan and Li, Yan and Cao, Xiangyang and Sun, Yue and Zhang, Chenghui},
  journal={IEEE Transactions on Cybernetics},
  volume={55},
  number={11},
  pages={5250--5263},
  year={2025},
  publisher={IEEE}
}

@article{peng2020voltage,
  title={Voltage-based distributed optimal control for generation cost minimization and bounded bus voltage regulation in DC microgrids},
  author={Peng, Jiangkai and Fan, Bo and Liu, Wenxin},
  journal={IEEE Transactions on Smart Grid},
  volume={12},
  number={1},
  pages={106--116},
  year={2020},
  publisher={IEEE}
}

@article{shen2024novel,
  title={A novel distributed primal-dual control algorithm for energy management of DC microgrids considering network constraints},
  author={Shen, Jiaming and Wang, Laili and Zhu, Lei},
  journal={International Journal of Electrical Power \& Energy Systems},
  volume={155},
  pages={109669},
  year={2024},
  publisher={Elsevier}
}

@article{peng2022distributed,
  title={Distributed periodic event-triggered optimal control of DC microgrids based on virtual incremental cost},
  author={Peng, Jiangkai and Fan, Bo and Tu, Zhenghong and Zhang, Wei and Liu, Wenxin},
  journal={IEEE/CAA Journal of Automatica Sinica},
  volume={9},
  number={4},
  pages={624--634},
  year={2022},
  publisher={IEEE}
}

@inproceedings{jane2023passivity,
  title={Passivity-based economic ports for optimal operation of networked dc microgrids},
  author={Jan{\'e}-Soneira, Pol and Malan, Albertus J and Prodan, Ionela and Hohmann, S{\"o}ren},
  booktitle={2023 62nd IEEE Conference on Decision and Control (CDC)},
  pages={1549--1554},
  year={2023},
  organization={IEEE}
}

@inproceedings{abdolmaleki2020economical,
  title={Economical secondary control of DC microgrids},
  author={Abdolmaleki, Babak and Shafiee, Qobad and Sadabadi, Mahdieh S and Dragi{\v{c}}evi{\'c}, Tomislav},
  booktitle={2020 IEEE 11th International Symposium on Power Electronics for Distributed Generation Systems (PEDG)},
  pages={304--308},
  year={2020},
  organization={IEEE}
}

@article{abdolmaleki2022distributed,
  title={Distributed control and optimization of dc microgrids: A port-hamiltonian approach},
  author={Abdolmaleki, Babak and Bergna-Diaz, Gilbert},
  journal={IEEE Access},
  volume={10},
  pages={64222--64233},
  year={2022},
  publisher={IEEE}
}

@article{alvarado2001stability,
  title={Stability analysis of interconnected power systems coupled with market dynamics},
  author={Alvarado, Fernando L and Meng, Jianping and DeMarco, Christopher L and Mota, Wellington S},
  journal={IEEE Transactions on power systems},
  volume={16},
  number={4},
  pages={695--701},
  year={2001},
  publisher={IEEE}
}

@article{stegink2016unifying,
  title={A unifying energy-based approach to stability of power grids with market dynamics},
  author={Stegink, Tjerk and De Persis, Claudio and van der Schaft, Arjan},
  journal={IEEE Transactions on Automatic Control},
  volume={62},
  number={6},
  pages={2612--2622},
  year={2016},
  publisher={IEEE}
}

@article{nahata2020passivity,
  title={A passivity-based approach to voltage stabilization in DC microgrids with ZIP loads},
  author={Nahata, Pulkit and Soloperto, Raffaele and Tucci, Michele and Martinelli, Andrea and Ferrari-Trecate, Giancarlo},
  journal={Automatica},
  volume={113},
  pages={108770},
  year={2020},
  publisher={Elsevier}
}

@article{michos2023robust,
  title={Robust two-layer control of DC microgrids with fluctuating constant power load demand},
  author={Michos, Grigoris and Baldivieso-Monasterios, Pablo Rodolfo and Konstantopoulos, George C and Trodden, Paul A},
  journal={IEEE Transactions on Control of Network Systems},
  volume={11},
  number={1},
  pages={427--438},
  year={2023},
  publisher={IEEE}
}

@article{jeeninga2022dc,
  title={DC power grids with constant-power loads—Part I: A full characterization of power flow feasibility, long-term voltage stability, and their correspondence},
  author={Jeeninga, Mark and De Persis, Claudio and Van der Schaft, Arjan},
  journal={IEEE Transactions on Automatic Control},
  volume={68},
  number={1},
  pages={2--17},
  year={2022},
  publisher={IEEE}
}

@article{jeeninga2022dc2,
  title={DC power grids with constant-power loads—Part II: Nonnegative power demands, conditions for feasibility, and high-voltage solutions},
  author={Jeeninga, Mark and De Persis, Claudio and Van der Schaft, Arjan},
  journal={IEEE Transactions on Automatic Control},
  volume={68},
  number={1},
  pages={18--30},
  year={2022},
  publisher={IEEE}
}

@inproceedings{najafirad2025dissipativity,
  title={Dissipativity-Based Distributed Droop-Free Control and Communication Topology Co-Design for DC Microgrids},
  author={Najafirad, Mohammad Javad and Welikala, Shirantha},
  booktitle={2025 American Control Conference (ACC)},
  pages={1153--1160},
  year={2025},
  organization={IEEE}
}

@inproceedings{najafirad2026dissipativity,
  title={Dissipativity-based distributed control and communication topology co-design for dc microgrids with zip loads},
  author={Najafirad, Mohammad Javad and Welikala, Shirantha},
  booktitle={2026 American Control Conference (ACC)},
  pages={2439--2446},
  year={2026},
  organization={IEEE}
}

@article{biyik2008area,
  title={Area aggregation and time-scale modeling for sparse nonlinear networks},
  author={B{\i}y{\i}k, Emrah and Arcak, Murat},
  journal={Systems \& Control Letters},
  volume={57},
  number={2},
  pages={142--149},
  year={2008},
  publisher={Elsevier}
}

@article{simpson2020analysis,
  title={Analysis and synthesis of low-gain integral controllers for nonlinear systems},
  author={Simpson-Porco, John W},
  journal={IEEE Transactions on Automatic Control},
  volume={66},
  number={9},
  pages={4148--4159},
  year={2020},
  publisher={IEEE}
}

@book{kokotovic1999singular,
  title={Singular perturbation methods in control: analysis and design},
  author={Kokotovi{\'c}, Petar and Khalil, Hassan K and O'reilly, John},
  year={1999},
  publisher={SIAM}
}

@article{morari1985robust,
  title={Robust stability of systems with integral control},
  author={Morari, Manfred},
  journal={IEEE Transactions on Automatic Control},
  volume={30},
  number={6},
  pages={574--577},
  year={1985},
  publisher={IEEE}
}

@article{grosdidier1985closed,
  title={Closed-loop properties from steady-state gain information},
  author={Grosdidier, Pierre and Morari, Manfred and Holt, Bradley R},
  journal={Industrial \& engineering chemistry fundamentals},
  volume={24},
  number={2},
  pages={221--235},
  year={1985},
  publisher={ACS Publications}
}

@article{campo1994achievable,
  title={Achievable closed-loop properties of systems under decentralized control: Conditions involving the steady-state gain},
  author={Campo, Peter J and Morari, Manfred},
  journal={IEEE Transactions on Automatic Control},
  volume={39},
  number={5},
  pages={932--943},
  year={1994},
  publisher={IEEE}
}

@article{chaiken1982combinatorial,
  title={A combinatorial proof of the all minors matrix tree theorem},
  author={Chaiken, Seth},
  journal={SIAM Journal on Algebraic Discrete Methods},
  volume={3},
  number={3},
  pages={319--329},
  year={1982},
  publisher={SIAM}
}

@article{chebotarev2006matrix,
  title={The matrix-forest theorem and measuring relations in small social groups},
  author={Chebotarev, Pavel and Shamis, Elena},
  journal={arXiv preprint math/0602070},
  year={2006}
}

@book{barsali2014benchmark,
  title={Benchmark systems for network integration of renewable and distributed energy resources},
  author={Barsali, Stefano and others},
  year={2014}
}

@article{thurner2018pandapower,
  title={pandapower—an open-source python tool for convenient modeling, analysis, and optimization of electric power systems},
  author={Thurner, Leon and Scheidler, Alexander and Sch{\"a}fer, Florian and Menke, Jan-Hendrik and Dollichon, Julian and Meier, Friederike and Meinecke, Steffen and Braun, Martin},
  journal={IEEE Transactions on Power Systems},
  volume={33},
  number={6},
  pages={6510--6521},
  year={2018},
  publisher={IEEE}
}

@inproceedings{hatziargyriou2009quantification,
  title={Quantification of economic, environmental and operational benefits of microgrids},
  author={Hatziargyriou, ND and Anastasiadis, AG and Vasiljevska, Julija and Tsikalakis, Antonis G},
  booktitle={2009 IEEE Bucharest PowerTech},
  pages={1--8},
  year={2009},
  organization={IEEE}
}

@article{davison1976multivariable,
  title={Multivariable tuning regulators: the feedforward and robust control of a general servomechanism problem},
  author={Davison, E},
  journal={IEEE Transactions on Automatic control},
  volume={21},
  number={1},
  pages={35--47},
  year={1976},
  publisher={IEEE}
}

@article{johnson1974second,
  title={Second, third and fourth order D-stability},
  author={Johnson, Charles R},
  journal={J. Research Nat. Bureau Standards USA B},
  volume={78},
  pages={11--13},
  year={1974}
}

\end{document}